\documentclass[aps,prl,reprint,amsmath,amssymb,superscriptaddress,floatfix,nofootinbib,longbibliography,noeprint]{revtex4-2}
\newif\ifwithsupplement
\withsupplementtrue
\usepackage[T1]{fontenc}
\usepackage{booktabs,mathtools}
\usepackage{lmodern,microtype,bm,graphicx,xcolor,tikz}
\usetikzlibrary{arrows.meta,calc,decorations.markings,decorations.pathmorphing}
\definecolor{linkblue}{HTML}{005989}
\usepackage[colorlinks,allcolors=linkblue,bookmarksnumbered]{hyperref}
\hypersetup{pdftitle={Three-Dimensional Bosonization Beyond the Planar Limit},pdfauthor={Yongwei Guo and Zhijin Li}}
\newcommand{\letterversion}{1}
\newcommand{\smref}[2]{\ifwithsupplement\ref{#1}\else#2\fi}
\newcommand{\Tr}{\operatorname{Tr}}
\newcommand{\lead}[1]{\par\textit{#1.}---}
\newcommand{\seuphysics}{School of Physics, Southeast University, 2 Sipailou Street, Nanjing 210096, China}
\newcommand{\seuyau}{Shing-Tung Yau Center, Southeast University, 2 Sipailou Street, Nanjing 210096, China}
\newcommand{\nf}{N_{\!f}}
\newcommand{\Zp}{Z_0}
\newcommand{\epsn}{\varepsilon}
\newcommand{\bX}{\mathcal B}
\begin{document}
\title{Three-Dimensional Bosonization Beyond the Planar Limit}
\author{Yongwei Guo}
\email{guoyw33@seu.edu.cn}
\affiliation{\seuphysics}
\affiliation{\seuyau}
\author{Zhijin Li}
\email{zhijin_li@seu.edu.cn}
\affiliation{\seuphysics}
\affiliation{\seuyau}
\begin{abstract}
Three-dimensional bosonization conjectures dual bosonic and fermionic descriptions across the large-$N$ family of Chern--Simons theories interpolating between critical bosons and free fermions. We test this duality beyond the planar limit by computing the first $1/N$ corrections to the correlation functions of the stress tensor $T$ and conserved current $J$, namely $\langle TT\rangle$, $\langle JJ\rangle$, $\langle TJJ\rangle$, and $\langle TTT\rangle$. At fixed flavor number $N_f$ and arbitrary 't Hooft coupling, both descriptions agree on all six independent coefficients. The two-point functions match in closed form and independently determine the Chern--Simons level shifts, while the parity-even and parity-odd three-point coefficients admit identical integral representations. This agreement beyond the planar relations provides strong dynamical evidence for the finite-rank bosonization dictionary in the fixed-$N_f$ conformal window.
\end{abstract}
\maketitle

Three-dimensional bosonization offers a way to study strongly interacting bosons at criticality using weakly coupled fermions. The simplest example relates a critical scalar coupled to a $U(1)_1$ Chern--Simons field to a free Dirac fermion. Attaching magnetic flux to charge changes the statistics of the excitations~\cite{polyakov}. Gauging global symmetries connects this conjecture to particle--vortex dualities~\cite{kt,ssww}.

Higher-spin holography motivated non-Abelian bosonization~\cite{kp,giombi,agub}. As the 't Hooft coupling varies, the bosonic and fermionic theories trace the same large-$N$ family of critical points in opposite directions~\cite{agury}. Slightly broken higher-spin symmetry fixes planar two- and three-point functions up to a few parameters~\cite{mzexact,mz}. After exchanging rank and level, explicit calculations on both sides agree throughout this family on the two-point normalizations and the parity-even and parity-odd three-point coefficients~\cite{agury,gy}. Crossing and higher-spin Ward identities also constrain four-point functions~\cite{tz,aaby,li,jjm,Silva:2021ece,jjskz,ku}. Further tests involve thermal free energies, scattering amplitudes, supersymmetric flows, line operators and higher-spin anomalous dimensions~\cite{thermal,scattering,gys,lines,higher}.

At finite rank the levels are quantized. The conjecture pairs individual theories, yet the planar correlators are insensitive to finite level shifts and can be unchanged by gauging baryon number. Aharony used massive deformations and the baryon--monopole map to distinguish three dualities~\cite{aharony}. Hsin and Seiberg proposed a fourth and related all four by gauging global symmetries and tracking background terms~\cite{hs,witten}. Anomalies, lattice constructions at level one and Abelian monopole spectra constrain these proposals~\cite{bhs,cz,cd}. Direct tests at general finite ranks remain scarce because the dual theories have no common weak-coupling regime.

We test all four dualities at first subleading order in $1/N$, focusing on the duality~\cite{aharony,hs}
\begin{equation}
 SU(N)_k \quad\longleftrightarrow\quad U(k)_{-N+\nf/2},
 \label{pair}
\end{equation}
with $\nf$ fundamental flavors of critical scalars on the left and regular Dirac fermions on the right. We use Yang--Mills levels and write $U(k)_p\equiv U(k)_{p,p}$. Section~\smref{sec:pairs}{S1} of the Supplemental Material~\cite{supp} gives the other three dualities and their correlators.

For $0<\nf<N$, a common scalar mass deformation gives $SU(N)_k$ or Higgses the theory to $SU(N-\nf)_k$, whereas opposite fermion mass signs give $U(k)_{-N}$ and $U(k)_{-N+\nf}$, paired by topological level-rank duality~\cite{hs}. Here we test Eq.~\eqref{pair} directly at the gapless critical point.

In the $U(k)$ theory the common phase rotation of the fermions is gauged. Bosonization maps a baryon of $N$ scalars to a unit-flux monopole and identifies the baryon and magnetic currents,
\begin{equation}
 J_B=\frac{j_b}{N}\quad\longleftrightarrow\quad
 J_M=\frac{k}{2\pi}\star d b ,
 \label{compact}
\end{equation}
where $j_b$ assigns unit charge to each scalar and $b=\mathrm{tr}\,a/k$ is the Abelian part of the $U(k)$ connection $a$.
We take $N,k$ large at fixed ratio and fixed $\nf$, with
\begin{equation}
 H=N+k,\quad \lambda=N/H,\quad u=k/H=1-\lambda .
 \label{scales}
\end{equation}
In the planar theory $\lambda\to0$ gives critical scalars and $\lambda\to1$ ($u\to0$) gives free fermions.

Conformal symmetry fixes \(\langle TT\rangle\) and \(\langle JJ\rangle\) up to their normalizations \(C_T\) and \(C_J\), respectively. At first subleading order, \(C_T\) probes the non-Abelian dynamics, while \(C_J\) also tests the baryon--flux map. Each of \(\langle TJJ\rangle\) and \(\langle TTT\rangle\) admits two parity-even structures, those of a free scalar and a free fermion, and one parity-odd structure~\cite{op,eo,gpy}. Ward identities leave four additional independent parameters governing the angular distributions of energy. At planar order, a common normalization and a single parity angle determine all six coefficients. Beyond this limit, these relations break down, yet bosonization requires the two theories to agree on all six corrections.

\lead{Two-point functions}
We compute the first subleading corrections to $C_J$ and $C_T$ by differentiating the fluctuation determinants in each theory.

For $\mathcal O=J,T$ of dimension $\Delta_{\mathcal O}=2,3$, respectively, we normalize the two-point functions as
\begin{equation}
 \langle\mathcal O(x)\mathcal O(0)\rangle
 =\frac{C_{\mathcal O}I_{\mathcal O}(x)}
 {16\pi^2|x|^{2\Delta_{\mathcal O}}},
 \label{norm}
\end{equation}
with the standard inversion tensors~\cite{op}. 
Earlier work computed $1/N$ corrections in vector models~\cite{petkou,diab} and Abelian gauge theories~\cite{hss,hstrack,gtk,glqed}, including magnetic currents~\cite{gtk,glqed}.

At planar order a single function governs both central charges,
\[
 N^2 C_J=\tfrac23 C_T=\nf P,\qquad
 P=2N S(\lambda)=2k S(u),
\]
where $S(x)=\sin(\pi x)/(\pi x)$. To compute the order-$N^0$ corrections, we first work at fixed 't Hooft coupling with unit-charge matter fields, and then include the finite level shift and the baryon--flux map of Eq.~\eqref{compact}.

At fixed 't Hooft coupling, only diagrams with two matter loops and no handles contribute to the gauge correction at order $H^0$. These diagrams have the topology of an annulus, with an independent flavor sum on each loop. We compute per flavor pair and restore the factor $\nf^2$ at the end.

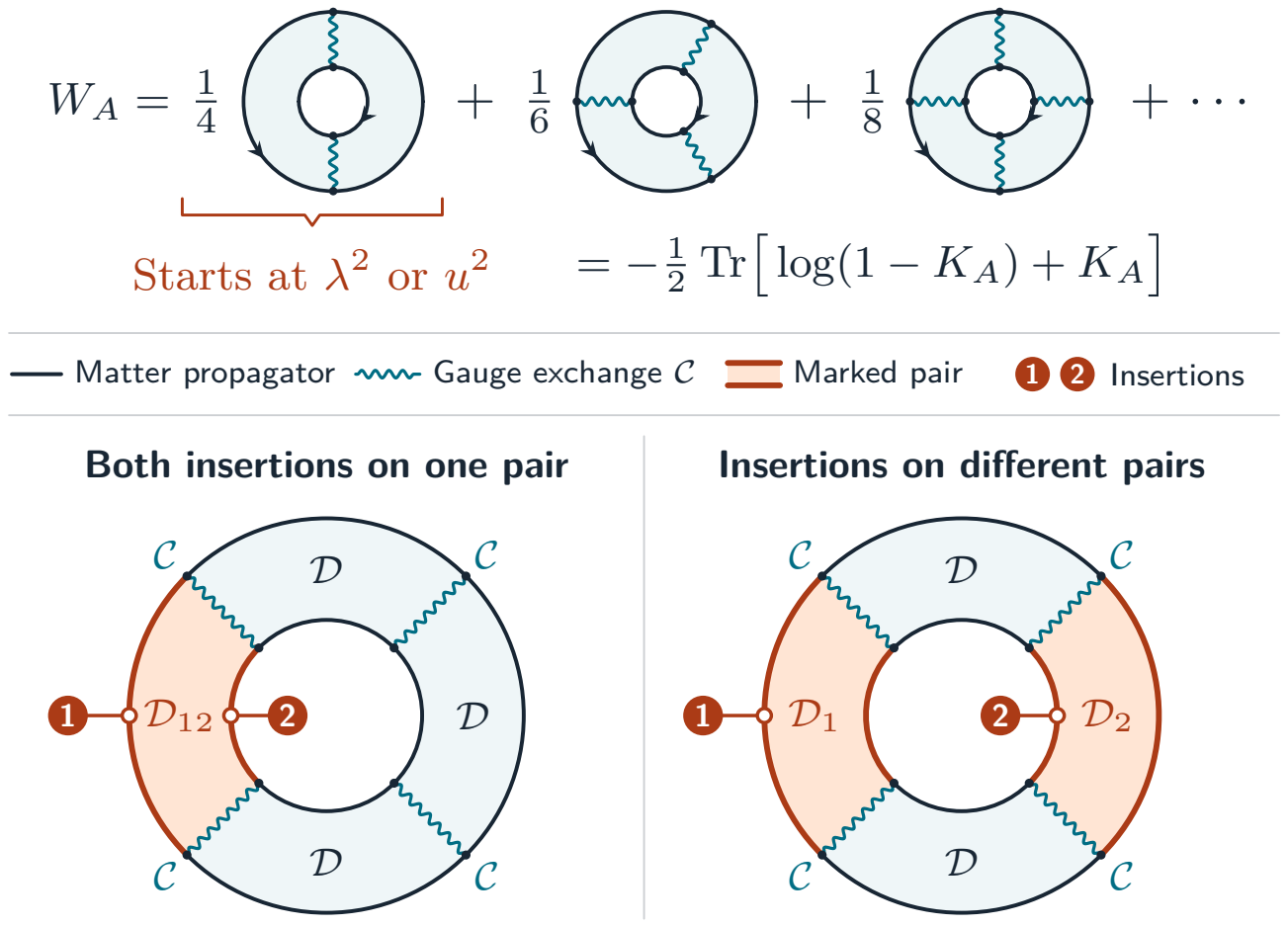
\begin{figure}[!tb]
 \centering
\begin{tikzpicture}[
  line cap=round,line join=round,inner sep=1pt,
  font=\fontsize{8.5pt}{10pt}\selectfont,
  fermion/.style={mqInk,line width=.7pt,postaction={decorate},
    decoration={markings,mark=at position .61 with
      {\arrow{Stealth[length=3.2pt,width=3pt]}}}},
  exchange/.style={mqBlue,line width=.6pt,decorate,
    decoration={snake,amplitude=.72pt,segment length=2.6pt,
    post length=.35pt,pre length=.35pt}},
  term/.style={text=mqInk,font=\normalsize}
]
\definecolor{mqInk}{HTML}{182634}
\definecolor{mqBlue}{HTML}{006D84}
\definecolor{mqRed}{HTML}{AB3B16}
\foreach \x/\m/\a in {1.87/2/90,4.10/3/60,6.33/4/90}{
  \begin{scope}[xshift=\x cm]
    \path[fill=mqBlue!7,even odd rule] (0,0) circle (.60) (0,0) circle (.23);
    \foreach \n in {1,...,\m}{
      \pgfmathsetmacro{\thetaA}{\a+360*\n/\m}
      \draw[exchange] (\thetaA:.23)--(\thetaA:.60);
    }
    \draw[fermion] (0:.60) arc (0:360:.60);
    \draw[fermion] (180:.23) arc (180:-180:.23);
    \foreach \n in {1,...,\m}{
      \pgfmathsetmacro{\thetaA}{\a+360*\n/\m}
      \fill[mqInk] (\thetaA:.23) circle (.8pt);
      \fill[mqInk] (\thetaA:.60) circle (.8pt);
    }
  \end{scope}
}
\node[text=mqInk] at (.37,0) {$W_{A}=$};
\node[term] at (1.02,0) {$\frac14$};
\node[term] at (2.82,0) {$+$};
\node[term] at (3.25,0) {$\frac16$};
\node[term] at (5.05,0) {$+$};
\node[term] at (5.48,0) {$\frac18$};
\node[term] at (7.63,0) {$+\,\cdots$};
\draw[mqRed,line width=.55pt] (.86,-.65) |- (1.68,-.76)
  -- (1.73,-.83) -- (1.78,-.76) -| (2.60,-.65);
\node[text=mqRed] at (1.73,-1.125) {Starts at $\lambda^2$ or $u^2$};
\node[text=mqInk] at (5.48,-1.095)
  {$\displaystyle =-\tfrac12\operatorname{Tr}\!\big[\log(1-K_A)+K_A\big]$};
\definecolor{mqPeach}{HTML}{FFE5D4}
\definecolor{mqIce}{HTML}{EFF6F8}
\begin{scope}[shift={(-.30,-1.55)},mqInk,inner sep=0pt,
 font=\sffamily\fontsize{6.1}{7}\selectfont,
 head/.style={font=\sffamily\bfseries\fontsize{7.4}{8}\selectfont},
 loopline/.style={draw=mqInk,line width=.74pt},
 markline/.style={draw=mqRed,line width=1.1pt},
 labelmath/.style={font=\fontsize{7.5}{8}\selectfont},
 num/.style={circle,fill=mqRed,text=white,minimum size=.266cm,font=\sffamily\bfseries\fontsize{6}{6}\selectfont}]
\draw[mqInk!22,line width=.35pt] (0,0)--(8.50,0) (0,-.55)--(8.50,-.55) (4.25,-.69)--(4.25,-3.92);
\draw[loopline] (.02,-.275)--(.35,-.275);
\node[right] at (.43,-.275) {Matter propagator};
\draw[exchange] (2.32,-.275)--(2.75,-.275);
\node[right] at (2.83,-.275) {Gauge exchange $\mathcal C$};
\fill[mqPeach] (4.81,-.35) rectangle (5.16,-.20);
\draw[markline] (4.81,-.35)--(5.16,-.35) (4.81,-.20)--(5.16,-.20);
\node[right] at (5.24,-.275) {Marked pair};
\node[num,scale=.87] at (6.85,-.275) {1};
\node[num,scale=.87] at (7.15,-.275) {2};
\node[right] at (7.36,-.275) {Insertions};
\node[head] at (2.125,-.90) {Both insertions on one pair};
\node[head] at (6.375,-.90) {Insertions on different pairs};
\foreach \side/\cx in {-1/2.125,1/6.375}{
 \begin{scope}[shift={(\cx,-2.56)}]
 \path[even odd rule,fill=mqIce] (0,0) circle (1.32) (0,0) circle (.64);
 \draw[loopline] (0,0) circle (1.32) (0,0) circle (.64);
 \foreach \ang in {0,90,180,270}{
  \pgfmathtruncatemacro{\hit}{(\ang==180)||((\side==1)&&(\ang==0))}
  \ifnum\hit=1
   \fill[mqPeach] (\ang-45:.64) arc[start angle=\ang-45,delta angle=90,radius=.64]
     --(\ang+45:1.32) arc[start angle=\ang+45,delta angle=-90,radius=1.32]--cycle;
   \foreach \rad in {1.32,.64}{
    \draw[markline] (\ang-45:\rad) arc[start angle=\ang-45,delta angle=90,radius=\rad];}
  \else
   \node[labelmath] at (\ang:.98) {$\mathcal D$};
  \fi
 }
 \foreach \ang in {45,135,225,315}{
  \draw[exchange] (\ang:.64)--(\ang:1.32);
  \foreach \rad in {.64,1.32}{\fill[mqInk] (\ang:\rad) circle (.86pt);}
  \node[labelmath,mqBlue] at (\ang:1.52) {$\mathcal C$};
 }
 \ifnum\side=-1
  \node[labelmath,mqRed] at (-.98,0) {$\mathcal D_{12}$};
 \else
  \node[labelmath,mqRed] at (-.98,0) {$\mathcal D_1$};
  \node[labelmath,mqRed] at (.98,0) {$\mathcal D_2$};
 \fi
 \foreach \xsrc/\xnum/\digit in {-1.32/-1.73/1,\side*.64/\side*.26/2}{
  \draw[mqRed,line width=.65pt] (\xsrc,0)--(\xnum,0);
  \filldraw[draw=mqRed,fill=white,line width=.65pt] (\xsrc,0) circle (.047);
  \node[num] at (\xnum,0) {\digit};
 }
 \end{scope}
}
\end{scope}
\end{tikzpicture}%
 \caption{\label{annulus}Top, gauge exchanges between two matter loops. Bottom, a schematic illustration of the two terms in Eq.~\eqref{quadratic} for four exchanges. Each sector pairs one propagator from each loop.}
\end{figure}

Each diagram in Fig.~\ref{annulus} consists of repeated building blocks. Each building block comprises a gauge exchange $\mathcal C$ and a pair of propagators $\mathcal D$, one from each matter loop, including their planar dressings. We denote the corresponding kernel by $K_A=\mathcal C\mathcal D$. A cycle of $m$ building blocks has $m$ choices of starting exchange and two choices of first loop, while a single gluon exchange vanishes by tracelessness. Summing over $m\ge2$ yields the gauge contribution to $\log Z$ per flavor pair,
\begin{equation}
 W_A=\frac12\sum_{m=2}^\infty\frac{\Tr K_A^m}{m}
 =-\tfrac12\Tr[\log(1-K_A)+K_A].
 \label{eq:gauge-annulus}
\end{equation}
For scalar theories, $U(\nf)$-symmetric criticality tunes both $(\phi^{\dagger}\phi)^2$ and the single-trace quartic $\mathrm{tr}[(\phi^{\dagger}\phi)^2]$~\cite{hs,jp,afm}; the resulting $\nf\times\nf$ Hermitian Hubbard--Stratonovich matrix yields $\nf^2$ identical fluctuation modes that contribute at the same order (per flavor pair),
\begin{equation}
 W_\sigma=-\frac12\operatorname{Tr}\log K_\sigma.
 \label{eq:sigma-determinant}
\end{equation}

We couple the matter to a background gauge field and metric. Each source derivative inserts a current or stress tensor on a pair of propagators, marked in Fig.~\ref{annulus}. The gauge exchanges between marked pairs form a geometric series $G=(1-K_A)^{-1}\mathcal C$.
With subscripts denoting source derivatives, the two source derivatives give
\begin{gather}
 \delta_1\delta_2 W_A=\tfrac12\Tr\big[
 (G-\mathcal C)\mathcal D_{12}+G\mathcal D_1G\mathcal D_2\big],
 \label{quadratic}\\
 \delta_1\delta_2 W_\sigma=\tfrac12\Tr\big[
 -K_\sigma^{-1}K_{\sigma,12}
 +K_\sigma^{-1}K_{\sigma,1}K_\sigma^{-1}K_{\sigma,2}\big].
 \label{quadratic-sigma}
\end{gather}
We extract $C_J$ and $C_T$ from the terms proportional to $|Q|$ and $|Q|^3$ in the respective two-point functions, where $Q$ denotes the external momentum.

At fixed 't Hooft coupling, let $h_J^\pm(x)$ and $h_T^\pm(x)$ denote the corrections per flavor pair to the current response for unit-charge matter and to $2C_T/3$, respectively. The plus sign refers to scalars at $x=\lambda$ and the minus sign to fermions at $x=u$.

The key simplification comes from comparing two couplings \emph{within the same theory}. A change of basis relates the equations for $G$ at $1-x$ and $1+x$, where the latter denotes analytic continuation.
Writing $y=\cos(\pi x)$, we find
\begin{equation}
 \begin{aligned}
 \frac{h_J^\pm(1-x)-h_J^\pm(1+x)}2
 &=\pm xy+\frac{x(1+y)S(x)}{2(1-x^2)},\\
 \frac{h_T^\pm(1-x)-h_T^\pm(1+x)}2
 &=\pm x[y-S(x)] .
 \end{aligned}
 \label{reflection}
\end{equation}
These identities fix the part of each response that is odd about $x=1$ without invoking bosonization. A particular solution of the reflection identities in Eq.~\eqref{reflection} is
\begin{align}
 R_J^\pm(x)&=\tfrac12[\pm x^2 y+(1-y)S(x)],\nonumber\\
 R_T^\pm(x)&=\pm x^2[y/2-S(x)] .
 \label{particular}
\end{align}
The remainder $g_{\mathcal O}^{\pm}=h_{\mathcal O}^\pm-R_{\mathcal O}^\pm$ is then even about $x=1$ by construction and even about $x=0$ by parity.
Thus $g_{\mathcal O}^{\pm}$ is periodic, $g_{\mathcal O}^{\pm}(x+2)=g_{\mathcal O}^{\pm}(x)$. 

\begingroup
\setlength{\abovedisplayskip}{6pt plus 1pt minus 2pt}
\setlength{\belowdisplayskip}{6pt plus 1pt minus 2pt}
As shown in Sec.~\smref{sec:growth}{S4.1} of the Supplemental Material~\cite{supp}, the pair resolvent $G$ introduces no poles in the complex $x$ plane, and bounding the dressed propagator phases alongside an integration by parts in the large-momentum tail shows that $g_{\mathcal O}^{\pm}$ is entire and satisfies
\begin{equation}
 |g_{\mathcal O}^{\pm}(x)|\leq C e^{(3\pi-\epsilon)|\Im x|} \label{eq:complex-growth}
\end{equation}
for some $C,\epsilon>0$. Shifting the contour for the $n$th Fourier coefficient eliminates all modes with $n\geq3$, leaving
\begin{equation}
 g_{\mathcal O}^{\pm}
 =A_{0,\mathcal O}^{\pm}+A_{1,\mathcal O}^{\pm}\cos(\pi x)+A_{2,\mathcal O}^{\pm}\cos(2\pi x).
 \label{harmonics}
\end{equation}
The three coefficients are fixed by $g(0)$, $g''(0)$, and $g(1)$, evaluated independently in each theory (Table~\smref{tab:reconstruction}{S1} in Sec.~\smref{sec:table-inputs}{S5.1} of the Supplemental Material~\cite{supp}). We obtain
\begin{align}
 h_J^\pm&=R_J^\pm-\frac{1+y}4+\frac{y^2}2
 -\frac{32y(y\pm1)}{9\pi^2},\nonumber\\
 h_T^\pm&=R_T^\pm+\frac{y(y-1)}4
 -\frac{4(y\pm1)(23y\pm2)}{45\pi^2}.
 \label{closed}
\end{align}
\endgroup

We now compare the two theories at the same integers $N,k$. Because the gauge propagators carry levels $H$ and $-H+\nf/2$, the fermionic 't Hooft coupling is shifted relative to $-u$:
\begin{equation}
 \lambda_f=\frac{k}{-H+\nf/2}
 =-u-\frac{\nf u^2}{2k}+O(k^{-2}).
 \label{shift}
\end{equation}
Since the planar contribution depends on the ’t Hooft coupling, this shift generates an additional correction to \(C_{\mathcal O}\). Indeed,
\begin{equation}
2N_fkS(\lambda_f)
=N_fP+N_f^2L(u)+O(k^{-1}),
\end{equation}
where \(L(u)=u^2S'(u)\).
For the stress tensor, the Abelian gauge field gives no additional contribution at this order by charge conjugation symmetry. Thus
\begin{align}
 \tfrac23 C_T^b&=\nf P+\nf^2 h_T^+(\lambda)+O(H^{-1}),\label{stress}\\
 \tfrac23 C_T^f&=\nf P+\nf^2[h_T^-(u)+L(u)]+O(H^{-1}).\nonumber
\end{align}
Substituting $\lambda=1-u$ in Eq.~\eqref{closed} immediately gives $h_T^+(\lambda)=h_T^-(u)+L(u)$, so $C_T^b=C_T^f$.

For scalars, $N^2 C_J^b$ is the current response of unit-charge matter. For fermions, Eq.~\eqref{compact} relates $\langle J_MJ_M\rangle$ to the full propagator of $b$. A single Abelian exchange between the two matter loops is allowed because the $U(1)$ generator has nonzero trace. The fermion diagrams give the parity-even part $z$ of the irreducible photon polarization in units of $|Q|/(2\pi)$,
\begin{equation}
 \frac{16}{\pi} z=\nf P+\nf^2[h_J^-(u)+L(u)]+O(H^{-1}).
 \label{eq:photon-even}
\end{equation}
The Abelian Chern--Simons level and the planar parity-odd contact term fix the real part of the inverse propagator~\cite{ghm,supp},
\begin{equation}
 w=Nk+\nf X+iz+O(1),
 \label{eq:inverse-photon}
\end{equation}
where $X=\tfrac H8[\cos(\pi\lambda)-1+2\lambda^2]$. Inverting the kernel gives the magnetic current response~\cite{witten},
\begin{equation}
 C_J^f=\frac{16k^2z}{\pi |w|^2}
 =\frac{16z}{\pi N^2}\left[1-\tfrac{2\nf X}{Nk}+O(H^{-2})\right].
 \label{conversion}
\end{equation}
For a background field this contact term affects only coincident points. Since $b$ is dynamical, the same term affects the parity-even flux correlator at separated points. We obtain
\begin{align}
 N^2 C_J^b&=\nf P+\nf^2 h_J^+(\lambda)+O(H^{-1}),\label{current}\\
 N^2 C_J^f&=\nf P+\nf^2\big[h_J^-(u)+L(u)-\tfrac{2PX}{Nk}\big]+O(H^{-1}).\nonumber
\end{align}
With $\lambda=1-u$, Eq.~\eqref{closed} gives
\begin{equation}
 h_J^+(\lambda)=h_J^-(u)+L(u)-\frac{2PX}{Nk},
 \label{difference}
\end{equation}
so $C_J^b=C_J^f$ for every $0<\lambda<1$.
At $N=k$, both theories predict a fractional increase of $(4-\pi)\nf/(16N)$ in the zero-temperature optical conductivity $\sigma_\infty\propto C_J$~\cite{rtv}, while $C_T$ decreases.

The two-point functions fix both Chern--Simons levels independently. In $U(k)_{p,q}$ the $SU(k)$ and $U(1)$ levels are $p$ and $kq$, respectively. Varying $p$ and $q$ gives
\begin{align}
 \delta\!\left(\tfrac23 C_T^f\right)&=2\nf L(u)\,\delta p,\\
 \delta(N^2 C_J^f)&=2\nf L(u)\,\delta p+\frac{2\nf P}{N}\,\delta q.
\end{align}
Matching both $C_T$ and $C_J$ therefore requires $\delta p=\delta q=0$, i.e., $p=q=-N+N_f/2$.

\lead{Three-point functions}
With $C_J$ and $C_T$ fixed, each of $\langle TJJ\rangle$ and $\langle TTT\rangle$ contains two independent conformal collider parameters~\cite{hofman,myers, collider}, which govern the angular distribution of energy produced by the corresponding source.
Although they are difficult to evaluate at generic coupling, we can establish agreement by showing that the two theories yield identical integral representations of the collider parameters.

We compute $\langle TJJ\rangle$ and $\langle TTT\rangle$ by differentiating Eqs.~\eqref{quadratic} and \eqref{quadratic-sigma} once more with respect to the background metric.
To establish agreement without evaluating the integrals, we must directly relate the scalar and fermionic kernels.

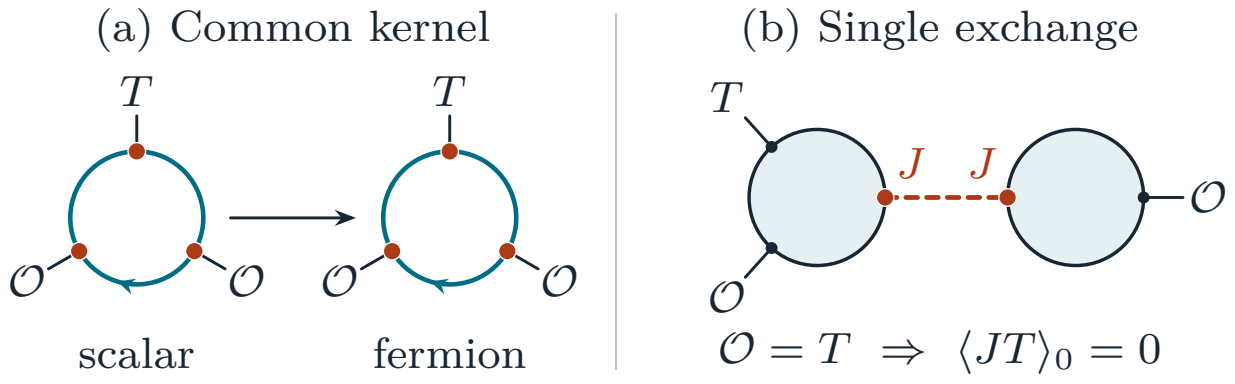
\begin{figure}[!tb]
 \centering
\begin{tikzpicture}[
  line cap=round,line join=round,inner sep=.9pt,
  font=\fontsize{8.25pt}{9.5pt}\selectfont,
  tracearc/.style={draw=mqBlue,line width=.86pt,postaction={decorate},
    decoration={markings,mark=at position .714 with
      {\arrow{Stealth[length=3.2pt,width=3pt]}}}},
  srcmark/.style={fill=mqRed,draw=white,line width=.25pt},
  leg/.style={draw=mqInk,line width=.55pt},
  blob/.style={draw=mqInk,line width=.65pt,fill=mqBlue!10},
  heading/.style={text=mqInk,font=\fontsize{8.25pt}{9.5pt}\selectfont}
]
\definecolor{mqInk}{HTML}{182634}
\definecolor{mqBlue}{HTML}{006D84}
\definecolor{mqRed}{HTML}{AB3B16}
\node[heading] at (1.96,1.24) {(a) Common kernel};
\node[heading] at (6.24,1.24) {(b) Single exchange};
\draw[mqInk!28,line width=.4pt] (4.10,-1.00)--(4.10,1.35);
\foreach \x/\d in {.93/6,3.00/2}{
  \begin{scope}[xshift=\x cm]
    \draw[tracearc] (150:.44) arc (150:-210:.44);
    \foreach \t/\op in {90/T,210/\mathcal{O},-30/\mathcal{O}}{
      \draw[leg] (\t:.44)--(\t:.675);
      \node[text=mqInk] at (\t:.84) {$\op$};
      \filldraw[srcmark] (\t:.44) circle (1.65pt);
    }
  \end{scope}
}
\draw[mqInk,line width=.55pt,-{Stealth[length=4pt]}] (1.55,0)--(2.38,0);
\node[text=mqInk] at (.93,-.89) {scalar};
\node[text=mqInk] at (3.00,-.89) {fermion};
\begin{scope}[shift={(5.43,.135)}]
  \draw[blob] (0,0) circle (.45);
  \foreach \t/\op in {132/T,228/\mathcal{O}}{
    \draw[leg] (\t:.45)--(\t:.71);
    \node[text=mqInk] at (\t:.89) {$\op$};
    \fill[mqInk] (\t:.45) circle (1.12pt);
  }
  \draw[blob] (1.71,0) circle (.45);
  \draw[leg] (2.16,0)--(2.42,0) node[text=mqInk,right] {$\mathcal{O}$};
  \fill[mqInk] (2.16,0) circle (1.12pt);
  \draw[draw=mqRed,line width=.9pt,dash pattern=on 2.2pt off 1.7pt]
    (.45,0)--(1.26,0);
  \foreach \t/\s in {.45/.62,1.26/1.09}{
    \filldraw[srcmark] (\t,0) circle (1.65pt);
    \node[text=mqRed] at (\s,.225) {$J$};
  }
\end{scope}
\node[text=mqInk] at (6.24,-.89) {$\mathcal{O}=T\ \Rightarrow\ \langle JT\rangle_0=0$};
\end{tikzpicture}%
 \caption{\label{cubic}(a) Cyclicity reduces the scalar trace to the fermion trace. (b) Cutting the subtracted single exchange exposes two planar correlators joined by current insertions (dashed link). For $\mathcal O=T$ the right factor vanishes.}
\end{figure}

We first consider the logarithmic terms in Eqs.~\eqref{eq:gauge-annulus} and \eqref{eq:sigma-determinant}.
Combining the two scalar determinants and performing a momentum-dependent change of basis, we obtain
\begin{equation}
\operatorname{Tr}\log(1-K_A)
+\operatorname{Tr}\log K_\sigma
\longrightarrow\operatorname{Tr}\log(1-UV),
\end{equation}
By cyclicity of the trace [Fig.~\ref{cubic}(a)], we have
\begin{equation}
\operatorname{Tr}\log(1-UV)
=\operatorname{Tr}\log(1-VU).
\end{equation}
Remarkably, $VU$ coincides with the fermionic kernel at the dual coupling $u=1-\lambda$.
Because our spin projections and signed regulator-mass subtractions eliminate local contact terms in the ordered cutoff limit~\cite{supp}, differentiating the common trace yields identical integral representations for all diagrams with multiple gauge exchanges.

The remaining difference arises from the single-exchange subtraction $-\tfrac12\operatorname{Tr}K_A$ in Eq.~\eqref{eq:gauge-annulus}.
Cutting the exchange between the two loops yields two planar correlators [Fig.~\ref{cubic}(b)].
For $\langle TTT\rangle$, one factor is $\langle JT\rangle_0$, which vanishes by charge conjugation. Thus the bosonic and fermionic results agree.
For $\langle TJJ\rangle$, however, both factors, $\langle TJJ\rangle_0$ and $\langle JJ\rangle_0$, are nonzero.
We show below that the resulting difference is precisely canceled by the baryon–flux map.

For $\mathcal O=J,T$, we decompose the three-point function as
\begin{equation}
\frac{\langle T\mathcal O\mathcal O\rangle}{C_{\mathcal O}}
=
\frac{1+\Re Z_{\mathcal O}}{2}\mathcal T_b
+\frac{1-\Re Z_{\mathcal O}}{2}\mathcal T_f
+\Im Z_{\mathcal O}\,\mathcal T_{\rm odd},
\end{equation}
where $\mathcal T_b$, $\mathcal T_f$, and $\mathcal T_{\rm odd}$ are the free scalar, free fermion, and parity-odd tensor structures.
We combine the conformal collider parameters $\gamma,t_4,\alpha_J,\alpha_T$~\cite{myers,multipoint,collider} into complex numbers $Z_J=-12\gamma+i\alpha_J/2$ and $Z_T=t_4/4+i\alpha_T/4$.
The energy flux in a fixed direction is described by the matrix
\begin{equation}
 M_{\mathcal O}=\begin{pmatrix}
 1+\Re Z_{\mathcal O}&\Im Z_{\mathcal O}\\
 \Im Z_{\mathcal O}&1-\Re Z_{\mathcal O}
 \end{pmatrix}
 \label{flux}
\end{equation}
acting on the two independent polarizations.
The eigenvalues $1\pm|Z_{\mathcal O}|$ are the maximum and minimum energy fluxes over all polarizations. By the averaged null energy condition~\cite{anec,anec2}, the minimum flux must be nonnegative. Each $Z_{\mathcal O}$ is therefore confined to the unit disk, yielding the conformal collider bounds~\cite{collider,bootbound,bootodd}
\begin{equation}
 (12\gamma)^2+(\alpha_J/2)^2\leq1,\qquad
 (t_4/4)^2+(\alpha_T/4)^2\leq1 .
 \label{bounds}
\end{equation}

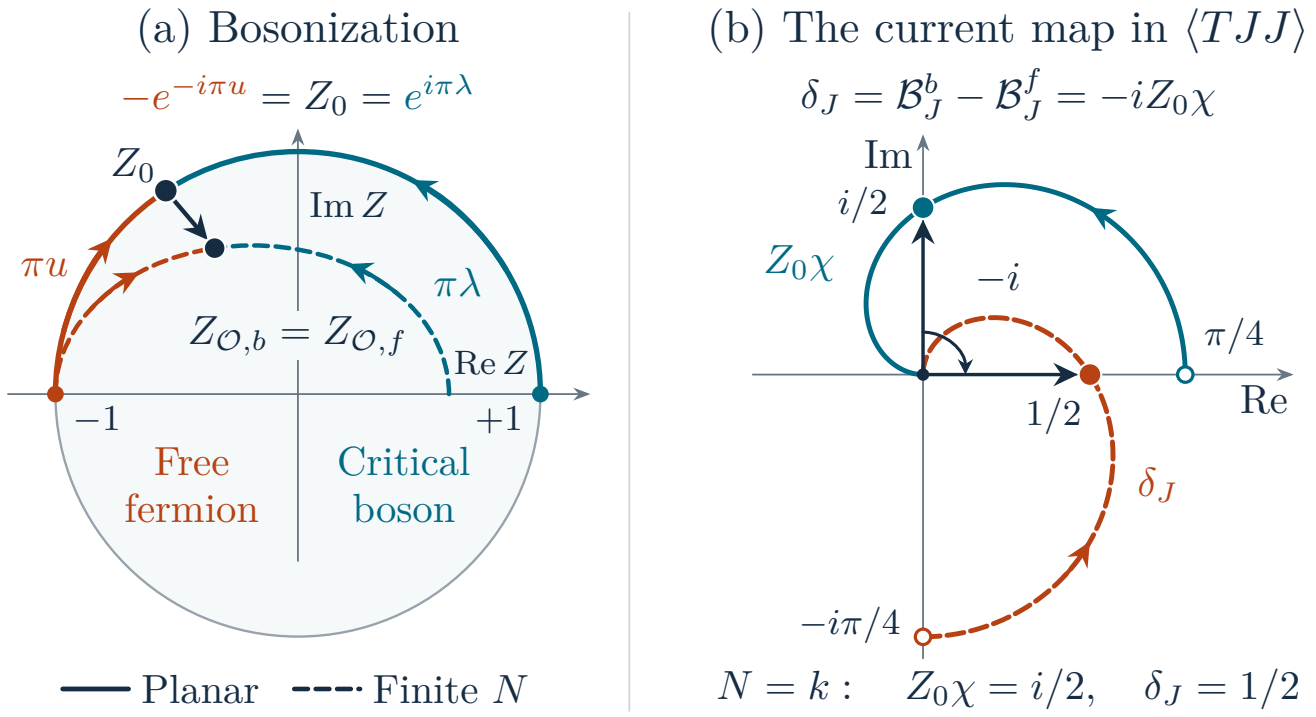
\begin{figure}[!tb]
 \centering
 \resizebox{\columnwidth}{!}{%
\begin{tikzpicture}[x=1cm,y=1cm, line cap=round,line join=round,
  font=\fontsize{9.5}{11}\selectfont,inner sep=1.1pt,
  axisline/.style={draw=ink!65,line width=.42pt,-{Stealth[length=4pt]}},
  smalltext/.style={font=\fontsize{8.5}{10}\selectfont},
  dir/.style={-{Stealth[length=5.7pt,width=5.4pt]}},
  head/.style={font=\fontsize{10.5}{12}\selectfont}]
\definecolor{ink}{HTML}{152C43}
\definecolor{sea}{HTML}{006984}
\definecolor{rust}{HTML}{B74112}
\begin{scope}[text=ink]
\node[head] at (0,2.98) {(a) Bosonization};
\node at (0,2.46) {$ {\color{rust}-e^{-i\pi u}}=Z_0={\color{sea}e^{i\pi\lambda}}$};
\def\rad{1.99}
\def\ang{123}
\def\bosonEnd{1.24}
\pgfmathsetmacro{\innerX}{(\rad+\bosonEnd)/2}
\pgfmathsetmacro{\innerCenter}{(\bosonEnd-\rad)/2}
\def\innerY{1.22}
\def\innerAng{101}
\coordinate (planar) at (\ang:\rad);
\coordinate (shared) at ({\innerCenter+\innerX*cos(\innerAng)},{\innerY*sin(\innerAng)});
\fill[sea!4] (0,0) circle (\rad);
\draw[ink!44,line width=.55pt] (180:\rad) arc (180:360:\rad);
\draw[axisline] (-2.38,0)--(2.40,0);
\draw[axisline] (0,-1.37)--(0,2.18);
\node[smalltext,anchor=west] at (.05,1.56) {$\mathrm{Im}\,Z$};
\node[font=\fontsize{7.9}{9}\selectfont] at (1.588,.26) {$\mathrm{Re}\,Z$};
\draw[rust,line width=1.25pt] (180:\rad) arc (180:\ang:\rad);
\draw[sea,line width=1.25pt] (0:\rad) arc (0:\ang:\rad);
\draw[rust,dir,line width=1.25pt] (165:\rad) arc (165:140:\rad);
\draw[sea,dir,line width=1.25pt] (31:\rad) arc (31:62:\rad);
\fill[rust] (-\rad,0) circle (1.95pt);
\fill[sea] (\rad,0) circle (1.95pt);
\node[sea] at (1.31,.92) {$\pi\lambda$};
\node[rust] at (-2.08,1.04) {$\pi u$};
\begin{scope}[shift={(\innerCenter,0)},xscale=\innerX,yscale=\innerY]
\draw[rust,line width=1.05pt,dash pattern=on 3.2pt off 1.8pt]
    (-1,0) arc (180:\innerAng:1);
\draw[sea,line width=1.05pt,dash pattern=on 3.2pt off 1.8pt]
    (1,0) arc (0:\innerAng:1);
\draw[rust,dir,line width=.98pt] (145:1) arc (145:125:1);
\draw[sea,dir,line width=.98pt] (42:1) arc (42:61:1);
\end{scope}
\node[anchor=south east] at ([shift={(-.03,.025)}]planar) {$Z_0$};
\draw[ink,dir,line width=1.02pt,shorten >=2.5pt] (planar)--(shared);
\filldraw[fill=ink,draw=white,line width=.6pt] (planar) circle (2.8pt);
\filldraw[fill=ink,draw=white,line width=.55pt] (shared) circle (2.55pt);
\node[fill=sea!4] at (.00,.48) {$Z_{\mathcal O,b}=Z_{\mathcal O,f}$};
\node[smalltext] at (-1.65,-.21) {$-1$};
\node[smalltext] at (1.65,-.21) {$+1$};
\node[rust,align=center] at (-.87,-.74) {Free\\fermion};
\node[sea,align=center] at (.87,-.74) {Critical\\boson};
\draw[ink,line width=1.12pt] (-1.93,-2.42)--(-1.39,-2.42);
\node[anchor=west] at (-1.33,-2.42) {Planar};
\draw[ink,line width=1.08pt,dash pattern=on 3.2pt off 1.8pt] (-.03,-2.42)--(.51,-2.42);
\node[anchor=west] at (.57,-2.42) {Finite $N$};
\end{scope}
\draw[ink!21] (2.72,-2.6)--(2.72,3.13);
\begin{scope}[shift={(5.83,0)},text=ink]
\node[head] at (0,2.98) {(b) The current map in $\langle TJJ\rangle$};
\node at (0,2.46) {$\delta_J=\mathcal B_J^b-\mathcal B_J^f=-i Z_0\chi$};
\pgfmathdeclarefunction{matchfactor}{1}{%
  \pgfmathparse{(#1<0.06) ? (pi/4)*(1-(pi*#1)^2/6+(pi*#1)^4/120) : sin(180*#1)/(4*max(0.05,#1))}%
}
\begin{scope}[shift={(-.70,.16)}]
\begin{scope}[x=2.74cm,y=2.74cm]
\draw[axisline] (-.51,0)--(1.11,0) node[below left,yshift=-1pt] {$\mathrm{Re}$};
\draw[axisline] (0,-.85)--(0,.72) node[below left,xshift=-1pt] {$\mathrm{Im}$};
\draw[sea,line width=1.15pt] plot[domain=0:1,samples=121]
  ({matchfactor(\x)*cos(180*\x)},{matchfactor(\x)*sin(180*\x)});
\draw[rust,line width=1.15pt,dash pattern=on 4pt off 1.6pt] plot[domain=0:1,samples=121]
  ({matchfactor(\x)*sin(180*\x)},{-matchfactor(\x)*cos(180*\x)});
\draw[sea,dir,line width=.98pt] plot[domain=.192:.25,samples=12]
   ({matchfactor(\x)*cos(180*\x)},{matchfactor(\x)*sin(180*\x)});
\draw[rust,dir,line width=.98pt] plot[domain=.192:.25,samples=12]
   ({matchfactor(\x)*sin(180*\x)},{-matchfactor(\x)*cos(180*\x)});
\draw[ink,line width=.8pt,dir,shorten >=2.8pt] (0,0)--(0,.5);
\draw[ink,line width=.8pt,dir,shorten >=2.8pt] (0,0)--(.5,0);
\draw[ink,line width=.72pt,-{Stealth[length=3.6pt,width=3.55pt]}] (0,.127) arc (90:0:.127);
\node at (.225,.287) {$-i$};
\filldraw[sea,draw=white,line width=.5pt] (0,.5) circle (2.65pt);
\filldraw[rust,draw=white,line width=.5pt] (.5,0) circle (2.65pt);
\node[sea,anchor=east] at (-.247,.333) {$Z_0\chi$};
\node[rust,anchor=west] at (.626,-.33) {$\delta_J$};
\node[smalltext,anchor=east] at (-.088,.507) {$i/2$};
\node[smalltext] at (.391,-.124) {$1/2$};
\filldraw[fill=white,draw=sea,line width=.75pt] (.7854,0) circle (1.8pt);
\filldraw[fill=white,draw=rust,line width=.75pt] (0,-.7854) circle (1.8pt);
\node[smalltext] at (.932,.116) {$\pi/4$};
\node[smalltext,anchor=east] at (-.05,-.749) {$-i\pi/4$};
\fill[ink] (0,0) circle (1.45pt);
\end{scope}
\end{scope}
\node at (0,-2.42) {$N=k:\quad Z_0\chi=i/2,\quad\delta_J=1/2$};
\end{scope}
\end{tikzpicture}%
}
 \caption{\label{disk}(a) The fermion and bosonic theories give the same planar point $Z_0$ and the same first correction (black arrow). (b) The difference $\delta_J$ between the first corrections (dashed) equals $Z_0\chi$ (solid) rotated clockwise by $\pi/2$. }
\end{figure}

At planar order, $Z_J$ and $Z_T$ trace the same semicircle on the boundary of the unit disk [Fig.~\ref{disk}(a)]~\cite{agury,gy,collider},
\begin{equation}
 Z_{\mathcal O,b}^{(0)}=e^{i\pi\lambda}=-e^{-i\pi u}
 =Z_{\mathcal O,f}^{(0)}\equiv\Zp .
 \label{circle}
\end{equation}
At $\lambda=0$, the critical boson has the same planar value $Z_0=+1$ as a free scalar.
The two descriptions reach the same point on the outer semicircle through an angle $\pi\lambda$ from the critical boson or $\pi u$ from the free fermion.
Beyond planar order, duality requires the corrections to both the magnitude and the phase of $Z_{\mathcal O}$ to agree.

In the fermionic theory, replacing each matter current in $\langle TJJ\rangle$ by the magnetic current introduces a factor of $(k/w)^2$ [cf. Eq.~\eqref{conversion}].
Dividing by $C_J$ cancels the magnitude of $(k/w)^2$, leaving only the phase $\bar w/w$.
Equations~\eqref{eq:photon-even} and \eqref{eq:inverse-photon} give
\begin{equation}
 \frac{\bar w}{w}=1-\frac{2i\,\Im w}{w}
 =1-i\epsn\chi+O(k^{-2}),
 \label{phase}
\end{equation}
where $\epsn=\nf/k$ and $\chi=\sin(\pi u)/(4\lambda)$.

Let $\bX_{\mathcal O}^{b,f}$ denote the coefficients of $\varepsilon$ in the expansion of $Z_{\mathcal O}^{b,f}$ (including the $\nf/2$ level shift) before conversion to magnetic flux.
Including the conversion to magnetic flux, we obtain
\begin{align}
 Z_{J,b}&=\Zp+\epsn\bX_J^b+O(k^{-2}),\nonumber\\
 Z_{J,f}&=\Zp+\epsn(\bX_J^f-i\chi\Zp)+O(k^{-2}).
 \label{zj}
\end{align}
Duality therefore requires $\delta_J\equiv \mathcal B_J^b-\mathcal B_J^f=-i\chi Z_0$.
Evaluating the product of $\langle TJJ\rangle_0$ and $\langle JJ\rangle_0$ in Fig.~\ref{cubic}(b), we obtain
\begin{equation}
 \begin{aligned}
 \delta_J
 =\frac{\sin^2(\pi u)+i\sin(\pi u)\cos(\pi u)}{4\lambda}=-i\chi\Zp .
 \end{aligned}
 \label{bridge}
\end{equation}
Figure~\ref{disk}(b) shows that $\delta_J$ is a clockwise quarter turn of $\Zp\chi$ at every coupling. 
For $\mathcal O=T$, the subtraction difference vanishes and no rotation enters, giving
\begin{align}
 Z_{T,b}&=\Zp+\epsn\bX_T^b,\nonumber\\
 Z_{T,f}&=\Zp+\epsn\bX_T^f,\qquad \bX_T^b=\bX_T^f .
 \label{zt}
\end{align}
Thus, we establish the matching of all four conformal collider parameters at first subleading order.
In the limit $\lambda\to0$, gauge interactions decouple and we recover the critical boson results~\cite{guoli},
\begin{align}
-12\gamma&=1-\frac{N_f}{N}\left(1-\frac{80}{9\pi^2}\right)+O(N^{-2}),\\
\frac{t_4}{4}&=1-\frac{N_f}{N}\left(\frac{20320}{9\pi^2}-\frac{686}{3}\right)+O(N^{-2}),
\end{align}
while parity requires \(\alpha_J=\alpha_T=0\).

The planar equality $Z_J=Z_T$ and saturation of the conformal collider bounds impose additional constraints beyond bosonization.
At weak fermionic coupling $u\ll1$, four-particle production generates a nonzero minimum energy flux $d_{\mathcal O}\equiv1-|Z_{\mathcal O}|$~\cite{guoli,glr}, giving
\begin{equation}
 \frac{k}{\nf}\binom{d_J}{d_T}
 =u^2\binom{14/9-\pi^2/8}{232/15-3\pi^2/2}
 +O(u^4,k^{-1}).
 \label{rates}
\end{equation}
Thus $d_T>d_J>0$, and both $Z_J$ and $Z_T$ move into the interior of the conformal collider disk. 
\lead{Discussion}
The agreement of all six coefficients at arbitrary 't Hooft coupling provides dynamical evidence for the finite-rank bosonization dictionary. The correlators also distinguish dualities related by gauging a global $U(1)$. Consider Eq.~\eqref{pair} and pair $3-$ in Sec.~\smref{sec:pairs}{S1} of the Supplemental Material~\cite{supp}. At $k=2N$, the $SU(N)_{2N}$ and $U(N)_{2N,N}$ scalar theories have the same planar $C_J$, whereas at order $1/N$, $C_J$ is smaller in the $U(N)$ theory by a fraction $5\nf/(24N)$ while $\langle TT\rangle$ and $\langle TTT\rangle$ remain identical.

At finite $N$ and $k$, critical bosonization holds only within a restricted flavor window: for $\nf\ge N$ scalar mass deformations no longer Higgs $SU(N)_k$ completely, and at larger $\nf$ spontaneous symmetry breaking or fixed-point merger sets a duality wall~\cite{ks,jp,afm}. Taking $H=N+k\to\infty$ at fixed $\nf$ probes $\nf\ll N,k$ deep inside the conformal window, yielding smooth polynomials in $\nf$ that test the quantized level shifts $+\nf/2$, $U(1)$ gauging, and baryon--monopole map at order $1/H$ while remaining insensitive to finite-$\nf/N$ phase transitions or $\mathcal O(e^{-H})$ effects; probing the duality wall at criticality would require resumming $(\nf/H)^n$ in the Veneziano limit of fixed $\nf/N$.

Likewise, a critical scalar coupled to $SU(2)_1$ and a Dirac fermion coupled to $U(1)_{-3/2}$ are conjectured to describe the same transition between a bosonic $\nu=1/2$ Laughlin state and a trivial insulator~\cite{gsf}. These small ranks lie beyond the reach of our expansion. Fuzzy-sphere calculations have identified the current and stress-tensor multiplets~\cite{zwh}. Comparing polarized matrix elements of $T$ in these states across dual descriptions would test $\langle TJJ\rangle$ and $\langle TTT\rangle$ nonperturbatively.

The truncation of all four functions $g_{\mathcal O}^{\pm}$ to the same three Fourier modes in Eq.~\eqref{harmonics} suggests a hidden structure in the conformal data at order $1/N$. We conjecture that the conformal bootstrap can recover the subleading corrections to both two- and three-point functions~\cite{skv,tz,li,jjm,jjskz,ku,aaby}. A first test would be to derive this truncation from crossing symmetry and the slightly broken higher-spin symmetry~\cite{mz}.

\begin{acknowledgments}
\textit{Acknowledgments.} We acknowledge support from the National Natural Science Foundation of China (Grant No.~12375061), Southeast University Startup Funding (No.~4007022314), and the Southeast University Global Engagement of Excellence Fund (No.~3360682401E). We used ChatGPT Codex to help draft and organize the manuscript, prepare diagrams and check algebraic and numerical relations.
\end{acknowledgments}

\bibliography{references}
\ifwithsupplement
  \clearpage
  \onecolumngrid
\ifdefined\letterversion
  \pdfbookmark[0]{Supplemental Material}{supplement}
\else
  \documentclass[10pt,letterpaper]{article}
  \usepackage[T1]{fontenc}
  \usepackage{lmodern,microtype}
  \usepackage[hmargin=1.0in,vmargin=0.95in,headheight=14pt,headsep=16pt]{geometry}
  \usepackage{amsmath,amssymb,mathtools,bm,booktabs,graphicx,xcolor}
  \usepackage{fancyhdr}
  \usepackage[numbers,sort&compress]{natbib}
  \definecolor{linkblue}{HTML}{005989}
  \usepackage[colorlinks,allcolors=linkblue,bookmarksnumbered]{hyperref}
  \hypersetup{pdftitle={Supplemental Material for Three-Dimensional Bosonization Beyond the Planar Limit},pdfauthor={Yongwei Guo and Zhijin Li}}
  \pagestyle{fancy}\fancyhf{}
  \fancyhead[L]{\small\itshape Three-Dimensional Bosonization Beyond the Planar Limit}
  \fancyhead[R]{\small Supplemental Material\quad\thepage}
  \renewcommand{\headrulewidth}{0.3pt}
  \begin{document}
  \thispagestyle{plain}
\fi
\newcommand{\lettereq}[2]{\ifdefined\letterversion\eqref{#1}\else(#2)\fi}
\providecommand{\Tr}{\operatorname{Tr}}
\providecommand{\tr}{\operatorname{tr}}
\providecommand{\nf}{N_{\!f}}
\newcommand{\BB}{\mathcal B}
\newcommand{\CC}{\mathcal C}
\newcommand{\DD}{\mathcal D}
\newcommand{\II}{\mathcal I}
\newcommand{\YY}{\mathcal Y}
\newcommand{\topic}[1]{\par\vspace{8pt plus 2pt minus 1pt}\noindent\textbf{#1.}\enspace\ignorespaces}
\setcounter{section}{0}
\setcounter{equation}{0}
\setcounter{table}{0}
\setcounter{secnumdepth}{2}
\makeatletter
\renewcommand{\p@subsection}{}
\makeatother
\renewcommand{\thesection}{S\arabic{section}}
\renewcommand{\thesubsection}{\thesection.\arabic{subsection}}
\renewcommand{\theequation}{S\arabic{equation}}
\renewcommand{\thetable}{S\arabic{table}}
\renewcommand{\theHsection}{supp.\arabic{section}}
\renewcommand{\theHequation}{supp.\arabic{equation}}
\renewcommand{\theHtable}{supp.\arabic{table}}
\begingroup
\linespread{1.12}\selectfont
\setlength{\emergencystretch}{1.5em}
\setlength{\abovedisplayskip}{10pt plus 2.5pt minus 2pt}
\setlength{\belowdisplayskip}{10pt plus 2.5pt minus 2pt}
\setlength{\abovedisplayshortskip}{6pt plus 2pt minus 1pt}
\setlength{\belowdisplayshortskip}{8pt plus 2pt minus 1pt}
\setlength{\jot}{6pt}
\allowdisplaybreaks[1]
\raggedbottom
\begin{center}
{\Large\bfseries Supplemental Material\par}
\vspace{6pt}
{\large\bfseries Three-Dimensional Bosonization Beyond the Planar Limit\par}
\vspace{6pt}
{\normalsize Yongwei Guo and Zhijin Li\par}
\vspace{6pt}
\end{center}
\section{Correlators for all four dualities}\label{sec:pairs}
Pair 1 is Eq.~\lettereq{pair}{1} of the Letter. We write $U(r)_{p,q}=[SU(r)_p\times U(1)_{rq}]/\mathbb Z_r$. At generic rank ratios all four pairs share the same stress-tensor data. The weights $b_a,f_a$ determine their current correlators. Set
\[
 p=-N+\nf/2,\qquad H=N+k,\qquad \lambda=N/H,\qquad u=k/H,\qquad L_\pm=k\pm N .
\]
The currents $J_B=J_m/r$ and $J_M=\star d\,\tr a/(2\pi)$ assign unit charge to a baryon and a unit-flux monopole, respectively. Both correlators are insensitive to the sign of the current map.

\begin{center}
\vspace{2pt}
\setlength{\tabcolsep}{8pt}
\renewcommand{\arraystretch}{1.32}
\begin{tabular}{@{}ccccccc@{}}
\toprule
Pair $a$& Critical scalars & Regular fermions & Current map & $L_a$ & $b_a$ & $f_a$\\
\midrule
$1$ & $SU(N)_k$ & $U(k)_{p,p}$ & $J_B\leftrightarrow J_M$ & $N$ & $0$ & $1$\\
$2$ & $U(N)_{k,k}$ & $SU(k)_p$ & $J_M\leftrightarrow J_B$ & $k$ & $1$ & $0$\\
$3+$ & $U(N)_{k,k+N}$ & $U(k)_{p,p-k}$ & $J_M\leftrightarrow J_M$ & $L_+$ & $k/L_+$ & $N/L_+$\\
$3-$ & $U(N)_{k,k-N}$ & $U(k)_{p,p+k}$ & $J_M\leftrightarrow J_M$ & $L_-$ & $k/L_-$ & $-N/L_-$\\
\bottomrule
\end{tabular}
\vspace{2pt}
\end{center}

Fix $\nf$ and $0<\lambda<1$ with $|L_a|$ of order $H$. Define
\[
 c_x=\cos(\pi x),\qquad s_x=\sin(\pi x),\qquad S_x=\frac{s_x}{\pi x},\qquad
 P=2NS_\lambda=2kS_u,\qquad Z_0=e^{i\pi\lambda}=-e^{-i\pi u}.
\]
For $\mathcal O=J,T$, $C_{\mathcal O}$ normalizes both $\langle\mathcal O\mathcal O\rangle$ and $\langle T\mathcal O\mathcal O\rangle$. The remaining three-point data are $Z_J=-12\gamma+i\alpha_J/2$ and $Z_T=t_4/4+i\alpha_T/4$. Multiplying $C_{J,a}$ by $L_a^2$ gives the same planar term for all pairs,
\begin{align}
 \tfrac23 C_T&=\nf P+\nf^2 R_T+O(H^{-1}),&
 L_a^2 C_{J,a}&=\nf P+\nf^2 R_{J,a}+O(H^{-1}),\nonumber\\
 Z_T&=Z_0+\frac{\nf}{k}V_T+O(k^{-2}),&
 Z_{J,a}&=Z_0+\frac{\nf}{k}V_{J,a}+O(k^{-2}).
 \label{eq:master}
\end{align}
Section~\ref{sec:harmonic} defines $(B,c_T)$ and $(F_0,F_T)$. With $X$ from Sec.~\ref{sec:match}, set
\[
 K_T=u c_u-\frac{s_u}{\pi},\qquad F=F_0+K_T,\qquad
 D=\frac{2PX}{Nk},\qquad \chi=\frac{s_u}{4\lambda},\qquad U=-i Z_0\chi .
\]

\begin{center}
\vspace{2pt}
\setlength{\tabcolsep}{10pt}
\renewcommand{\arraystretch}{1.30}
\begin{tabular}{@{}lccc@{}}
\toprule
Observable & Scalars at $\lambda$ & Fermions at $u$ & Common value \\
\midrule
$\langle TT\rangle\quad R_T$ & $c_T$ & $F_T+K_T$ & $c_T$\\
$\langle JJ\rangle\quad R_{J,a}$ & $B+b_a D$ & $F-f_a D$ & $f_a B+b_a F$\\
$\langle TTT\rangle\quad V_T$ & $\BB_T^b$ & $\BB_T^f$ & $\BB_T^f$\\
$\langle TJJ\rangle\quad V_{J,a}$ & $\BB_J^b-b_a U$ & $\BB_J^f+f_a U$ & $\BB_J^f+f_a U$\\
\bottomrule
\end{tabular}
\vspace{2pt}
\end{center}

The current responses agree because $b_a+f_a=1$, $F-B=D$ (Sec.~\ref{sec:match}) and $\BB_J^b-\BB_J^f=U$ (Sec.~\ref{sec:flux}). Equations~\eqref{eq:normalizedJ} and \eqref{eq:normalizedT} give the fermion coefficients before conversion to flux.

\section{Gauging the common charge}\label{sec:center}
Aharony~\cite{aharony} proposed pairs 1, 2 and $3+$. Pairs 2 and $3\pm$ in Eq.~(5.1) of Ref.~\cite{hs} follow from gauging the common compact $U(1)$ of pair 1~\cite{witten}. To track the levels, split the $U(r)_{p',q}$ connection locally as $a=a_{\rm su}+b\,\mathbf 1_r$. The Abelian field $b$ has level $rq$ and the $\mathbb Z_r$ quotient fixes the allowed fluxes. With the determinant phase of Ref.~\cite{hs}, the integer level $\nf-N$ gives massive levels $-N$ and $\nf-N$. Their midpoint $p=-N+\nf/2$ incorporates the parity anomaly. The same prescription applies to the second level.

\topic{From pair 1 to the other three pairs}
Add a level $s$ to the common background field, gauge it and couple its flux to a new background. On the scalar side the original baryon source becomes $Nb$, giving the Abelian level $Nk+sN^2$. On the fermion side the new gauge field couples to $b$ with strength $k$. The Abelian level matrix is
\[
 \begin{pmatrix}kp&k\\ k&s\end{pmatrix}.
\]
For $s=0$ the new field constrains the trace of the connection, leaving $SU(k)$ in pair 2. For $s=\pm1$ integrating it out gives $kp-k^2/s$, hence pairs $3\pm$. We follow Ref.~\cite{hs} for spin, gravitational and background terms.

\topic{From matter to magnetic current}
Write $\zeta=x+i\pi C_m/16$ for the matter response irreducible under cutting one $b$ propagator. Here $x$ is a parity-odd contact term and $C_m$ measures the separated correlator. In units of $|Q|/(2\pi)$ the transverse kernel is $\Im\zeta\,\mathbf1+\Re\zeta\,R$ with $R_{\mu\nu}=\epsilon_{\mu\nu\rho}Q^\rho/|Q|$ and $R^2=-\mathbf1$. The flux source couples to $b$ with strength $r$. For a bare level $\Lambda=-rq$, inversion gives
\begin{equation}
 \zeta_M=-\frac{r^2}{\Lambda+\zeta},\qquad
 C_M=\frac{r^2 C_m}{|\Lambda+\zeta|^2},\qquad
 Z_{J,M}=\frac{\Lambda+\bar\zeta}{\Lambda+\zeta}\, Z_{J,m}.
 \label{eq:mag}
\end{equation}
At this order each current leg in $\langle TJJ\rangle$ acquires the same complex factor. Dividing by $C_M$ cancels its squared modulus, leaving the phase in Eq.~\eqref{eq:mag}. A single $b$ exchange between stress insertions vanishes by charge conjugation, which forbids a current expectation value in a metric background.

\topic{A measurable difference between pairs}
At $k=2N$, pairs 1 and $3-$ have $L_a=N$, $R_{J,1}=B$ and $R_{J,3-}=B+2D$. Since $X=-5N/48$, Eq.~\eqref{eq:master} gives
\[
 \frac{C_{J,3-}}{C_{J,1}}=1-\frac{5\nf}{24N}+O(N^{-2}).
\]
For any two pairs at a generic ratio the common integral in $\langle TJJ\rangle$ cancels, giving
\[
 Z_{J,a}-Z_{J,a'}=\frac{\nf}{k}(f_a-f_{a'})U+O(k^{-2}).
\]
At $N=k$ this predicts equal spacing of the parity-even coefficients,
\[
 \gamma_1-\gamma_{3+}=\gamma_{3+}-\gamma_2=-\frac{\nf}{48k}+O(k^{-2}).
\]
The three parity-odd coefficients agree to this order.

\topic{Pair $3-$ at fixed $d=k-N$}
The bare level is at most of order $N$, so the matter response contributes at leading order to the denominator of Eq.~\eqref{eq:mag}. The contacts in Sec.~\ref{sec:match} give $\Lambda+\zeta=N\Omega_d+O(1)$ on both sides, with $\Omega_d=-d+\nf(-1+2i)/8$. Consequently
\begin{align}
 C_J&=\frac{4\nf N}{\pi|\Omega_d|^2}+O(1),&
 \tfrac23 C_T&=\frac{4\nf N}{\pi}+O(1),\nonumber\\
 Z_J&=i\frac{\overline\Omega_d}{\Omega_d}+O(N^{-1}),&
 Z_T&=i+O(N^{-1}).
 \label{eq:fixed}
\end{align}
The scaling of $C_J$ changes from $1/N$ to $N$. At $d=0$, $C_J\sim256N/(5\pi\nf)$ and $Z_J\to-4/5-3i/5$. Here we establish only the leading match. The next order requires the determinant of transverse $b$ fluctuations, which probes $\langle TTJJ\rangle$ and $\langle TTTJJ\rangle$.
\section{From two matter loops to a fluctuation determinant}\label{sec:det}
\topic{Counting loops and flavors}
A connected diagram of genus $g$ with $b$ matter boundaries scales as $r^{2-2g-b}$ at rank $r$. At order one only the annulus contributes to the gauge correction. Each boundary has an independent flavor sum, so the annulus carries $\nf^2$ and the disk $\nf$. Dividing by the disk response leaves a single factor of $\nf$ in Eq.~\eqref{eq:master}.

\topic{Density fluctuations of critical scalars}
For $M^i{}_j=\phi^{\dagger i}\phi_j$, the quartics $\tr(M^2)$ and $(\tr M)^2$ are independent for $\nf>1$~\cite{hs,jp,afm}. We tune both the trace and traceless channels to criticality. On the uncondensed, flavor-symmetric branch the Hermitian multiplier $\Sigma$ has saddle $\sigma_*\mathbf1_{\nf}$. Its Hessian gives $\nf^2$ identical density determinants in an orthonormal flavor basis. Tuning only the trace would give one copy. Per flavor pair the two contributions to $\log Z$ are
\begin{equation}
 \begin{aligned}
 W_{1,b}&=\tfrac12\langle\mathcal L^2\rangle_c-\tfrac12\Tr\log K_\sigma,\\
 \mathcal L&=-\Tr\log(-D^2+R/8+i\sigma),\qquad
 K_\sigma=-\delta_\sigma^2\langle\mathcal L\rangle .
 \end{aligned}
 \label{eq:scalar}
\end{equation}
The first term connects two loops by gauge exchange. The second accounts for density fluctuations. Both use the planar saddle in the presence of sources. Its subleading displacement multiplies a vanishing first variation. To combine the terms at finite resolution, let $A_2$ denote the pair of dressed lines, $V$ the gauge exchange, and $e,f$ density insertion and integration. Then
\[
 \det[1-(V+\xi ef)A_2]=\det(1-VA_2)\det[1-\xi f A_2(1-VA_2)^{-1}e].
\]
Dividing out source-independent factors and taking $\xi\to\infty$ gives the critical Hessian in the second determinant. Regular fermions have only the gauge contribution, obtained by Gaussian integration over the bilocal exchange field.

\topic{Summing gauge exchanges}
In axial gauge, integrating the relative energy leaves a dressed pair matrix $\DD$ and an exchange $\CC=\bar\partial^{-1}$ with kernel $1/(z-w)$ in measure $d^2w/\pi$~\cite{agury,gy}. A cycle of $m$ steps $K=\CC\DD$ has $2m$ choices of starting exchange and first loop. Subtracting the single traceless exchange gives
\begin{equation}
 W_A=\frac12\sum_{m\ge2}\frac{\Tr K^m}{m}
 =-\frac12\Tr[\log(1-K)+K],\qquad G=(\bar\partial-\DD)^{-1}.
 \label{eq:log}
\end{equation}

\topic{Inserting the sources}
Let $\DD_I$ be the total derivative at zero sources. The first derivative cancels $1/m$ and leaves $G=(1-K)^{-1}\CC$. The second acts at the same site or on $G$ via $\delta_2 G=G\DD_2G$, giving
\begin{equation}
 \delta_1\delta_2 W_A=\frac12\Tr\big[(G-\CC)\DD_{12}+G\DD_1G\DD_2\big].
 \label{eq:quadratic}
\end{equation}
For source frequencies $\pm Q$ the two distinct pairs in the second term carry energies $t$ and $t+Q$. In the density determinant charge conjugation eliminates the product of first variations for the current. It survives for stress.

\topic{Order of limits}
At coincident points remove the unit Cauchy pole by an angular average. Take the transverse plane limit at fixed pair energy $t$ and transfer $K_\perp$, integrate symmetrically in $t$ and finally integrate over $K_\perp$. For stress insertions sum on each line over gaps $h_l=\mu+lM$ with weights $\omega_l=(1,-3,3,-1)_l$, $0\le l\le3$. The fermion regulator masses are negative. Tune the light field, then take $\mu\to0^+$ before $M\to\infty$. The signed sum cancels the first three mass moments. Changing this order can change finite surface terms.
\section{Reconstructing the two-point functions}\label{sec:harmonic}
We need the nonlocal part of Eq.~\eqref{eq:quadratic} and its density analogue. For momenta $\pm Q$ along the third axis, take $v_\pm=(1,\pm i,0)/\sqrt2$. In the conventions of Ref.~\cite{op} the two projections give
\[
 \langle J_-J_+\rangle_{\rm nonlocal}=-\frac{|Q|}{32}C_m,\qquad
 \langle T_{--}T_{++}\rangle_{\rm nonlocal}=\frac{|Q|^3}{256}\,\frac{2 C_T}{3}.
\]
We subtract the constant for $J$ and the constant and $Q^2$ terms for $T$. A free unit-charge scalar or Dirac fermion has $C_m=2$ and $C_T=3$. At fixed coupling the per-flavor-pair corrections to $(C_m,2C_T/3)$ are $(B,c_T)=(h_J^+,h_T^+)$ at $x=\lambda$ and $(F_0,F_T)=(h_J^-,h_T^-)$ at $x=u$.

\topic{Reflection within each theory}
A change of basis relates the pair equations at $1-v$ and $1+v$. In the current trace the common nonlocal terms cancel. The finite local trace gives the sine term in Eq.~\lettereq{reflection}{9} of the Letter, while translation of the large-transfer boundary gives the cosine term.

In the stress trace reflection reverses the effective spinor mass. Terms with two light lines cancel by parity and those with two heavy lines are analytic in $Q$. A mixed pair shifts the disk response $f(x)=2S_x$. The exchange insertions for opposite regulator signs differ by $v^2$ and the heavy weights sum to $-1$. The scalar stress half-difference is therefore $-v^2 f'(-v)/2$. These relations hold for $0<v<1$, with $1+v$ defined by analytic continuation. No duality assumption enters.

Subtracting the particular solutions $R_{\mathcal O}^\pm$ in Eq.~\lettereq{particular}{10} of the Letter gives $g=h-R$, even about zero by parity and about one by reflection.

\subsection{The strict growth bound}\label{sec:growth}
Periodicity alone allows $\cos(3\pi x)$. To exclude it we bound the phases in Eq.~\eqref{eq:quadratic}
and isolate the only contribution that can approach exponential type $3\pi$.
Set $|Q|=1$ and $\xi=x$ for scalars or $\xi=1-x$ for the transformed fermions.

\topic{Phases of the pair propagator}
With measure $d^2w/\pi$, the two active rows give
$G_t(z,w)=U_t(z,w)/(z-w)$, where $U_t(z,w)=\mathcal F_t(z)\mathcal F_t(w)^{-1}$
and $\bar\partial\mathcal F_t=\DD_t\mathcal F_t$.
For scalars this includes the density row by a Schur complement. The fermion basis change
requires the local trace above. Local terms and single exchanges contain at most two planar trigonometric factors.
For real transverse transfer $K$ put $a=z+K/2$, $b=z-K/2$, $A^2=2|a|^2+m^2$, $B^2=2|b|^2+n^2$,
$\Sigma=A+B$, $M=m+n$, $P_t^2=2K^2+t^2$ and $D=2[\bar a/(A+m)+\bar b/(B+n)]$.
Use $m=n=0$ for $J$ and keep both gaps positive initially for $T$.
The frame has phases $\exp[\mathrm i\xi(-\psi_t\pm\Theta_t)]$, with
\[
 \psi_t=\arctan(t/\Sigma),\qquad
 \cos\Theta_t=\frac{P_t^2+M^2+(an+bm)D}{\sqrt{(P_t^2+M^2)(\Sigma^2+t^2)}},\qquad
 \theta_t=|\Re\Theta_t|\le\pi/2 .
\]
Since $|\cos\Theta_t|\le3$, the imaginary part of $\Theta_t$ is bounded.
Write $\eta_r=2\arctan[1/(2r)]$, $\eta_0=\pi$.
The two dressed vertices on line $a$ contain $e^{-\mathrm i\xi\eta_A}$ and
$e^{-\mathrm i\xi(\eta_m-\eta_A)}$, respectively, besides phase-independent terms.
Line $b$ uses $(B,n)$. With $\Delta=\psi_{t+1}-\psi_t$ and $\vartheta=\theta_t+\theta_{t+1}$, we need
\[
 \vartheta+\Delta\le\pi,\qquad \vartheta-\Delta+\eta_{\min(A,B)}\le\pi .
\]
First, $\theta_t\le\theta_t^*=\arctan[2\sqrt{AB}/\sqrt{(A-B)^2+t^2}]\le\pi/2-|\psi_t|$.
Indeed, put $Z=2\Re(a\bar b)$, $T_0=AB+mn-Z$, $L_0+\mathrm i I=(an+bm)D$.
Then $T_0+L_0=An+Bm+(AB-mn)[1-Z/((A+m)(B+n))]$ and
$I^2\le AB(An+Bm)\le AB(T_0+L_0)$. Substitution of
$P_t^2+M^2=(A-B)^2+t^2+2T_0$ gives
$(\Re c)^2/v-(\Im c)^2/(1-v)\ge1$ at $v=\cos^2\theta_t^*$ for $c=\cos\Theta_t$.
This expression decreases to unity at $v=\cos^2\theta_t$.
The first phase bound follows. For the second take $A\le B$ and put
$\phi(s)=\pi/2-\theta_s^*+\psi_s$. Then $\Sigma\cos\phi+s\sin\phi=2\sqrt{AB}$.
Write $v+y=\phi(-t)$ and $v-y=\phi(t+1)$. If $v<\pi/2$, adding the two expressions for $s$ gives
\[
 1=\frac{2\sin v(2\sqrt{AB}\cos y-\Sigma\cos v)}{\cos^2y-\cos^2v}
 \le 2A\tan v,\qquad\text{since}\quad(\sqrt A\cos y-\sqrt B\cos v)^2\ge0 .
\]
Thus $2v\ge\eta_A$, which also holds for $v\ge\pi/2$ and by continuity at degeneracies.

On vertical strips with $\Im\xi>0$, each vertex and its adjacent rotations together have rates bounded by
$\vartheta-\Delta+\eta_A\le\pi$ and $\vartheta+\Delta+\eta_m-\eta_A\le2\pi$.
At a single site the diagonal and mixed insertion give at most
$2\theta_t+\pi+|\eta_A-\eta_B|\le2\pi$, since
$\tan(|\eta_A-\eta_B|/2)=2|A-B|/(1+4AB)\le|A-B|/(2\sqrt{AB})$.

\topic{The limiting contribution}
Approaching $3\pi$ requires $A\to\infty$, $m\to0$ and $\theta_j\to\pi/2$ at the second site $w$
for $j=o,i$ with $o=t$, $i=t+1$, since $\Delta\le1/\Sigma$.
From $L_0\ge-\sqrt2|K|M$ we have
$\Re\cos\Theta_j\ge\sqrt{P_j^2+M^2}/(2\sqrt{\Sigma^2+j^2})$.
Thus $A\sim B\sim\sqrt2|w|$, $P_j/\Sigma\to0$ and, using $L_0\sim\Sigma M$, $M/P_j\to0$.
Choose a smooth $\chi$ supported where $(1+P_o+P_i)/|w|$ and both $M/P_j$ are below a fixed small $\delta$,
equal to one below $\delta/2$. Outside this plateau the rate has a uniform gap.
Inside, only the transition $(i,-)\to(o,+)$ can approach the limit.

\topic{Covariant derivative}
At $w$ replace $z$ by $w$ in $a,b$. Write $\omega=-\mathrm i$, $\nu_j=\mathrm i j$,
$L=aB+bA$, $E=e_{12}$, and take $C_j\sim wP_j$. In rotation coordinates the connection is $\xi\mathsf M_j$, where
\[
 C_j^2=abP_j^2+K(bm^2-an^2),\quad
 N_j=\begin{pmatrix}0&-C_j^2\\1&0\end{pmatrix},\quad
 \Pi_{j,\pm}=\tfrac12(1\pm N_j/(\mathrm i C_j)),\quad
 \mathsf M_j=\frac{\nu_j L\mathbf1+\Sigma N_j}{AB(\Sigma^2+j^2)}.
\]
The basis change $T_j$ is $1-\xi LE$ for $J$. For $T$ it maps $(X,Y)$ to $(X',v)$ with
$v=(Y+\xi DX)/(\Sigma+\nu_j)$ and $X'=(\Sigma-\nu_j)X-Lv$.
Using $\bar\partial\Theta_j=C_j(1/A+1/B)/(\Sigma^2+j^2)$ gives the frame
\[
 \mathcal F_j=T_j^{-1}e^{-\mathrm i\xi\psi_j}e^{\xi\Theta_j N_j/C_j}
 [1-wP_j\cot(\xi\alpha_j)E],\qquad \alpha_j=\arctan(P_j/M),
\]
where the final factor imposes the critical density condition and $\alpha_j=\pi/2$ at $M=0$.

Set $W=e^{-\mathrm i\xi(\eta_m-\eta_A)}$, so $\bar\partial W=\xi d_AW$ with $d_A=4a\omega/[A(4A^2+1)]$.
Write $p=a\nu_o-K\omega/2$, $r=a\nu_i+K\omega/2$, $D_a=bA^2-aB^2+a\nu_i\nu_o-K/4$,
$H=\binom p1(1,r)/D_a$. In these coordinates the exponential part of the varied connection is
$\xi hW(d_AQ+Q\mathsf M_i-\mathsf M_oQ)$ with local factors
\[
 (h,Q)_J=\left(1,\frac{\mathrm i}{8a}(H-aE)\right),\qquad
 (h,Q)_T=\left(-\frac{(4m^2+1)^2}{128a^4},\frac{a^2}{\omega}(KE-H)\right).
\]
For stress, the variations of line energy, twice the auxiliary field and twice the equal-time propagator
in units of $hW$ are $f=-2a^2/(2A-\omega)$, $a/\omega$ and $4a^2/[A(4A^2+1)]$.
Substitution uses $bA^2-aB^2=2Kab+bm^2-an^2$. The basis variation $\dot T$ in the same units has
$\dot v=(aX/\omega-fv)/(\Sigma+\nu_o)$ and $\dot X'=f(X-bv)-L\dot v$ with incoming $v$.
For $J$, $\dot T=0$.

The apparent poles of $H$ cancel after projection. Since $p^2+C_o^2=r^2+C_i^2=KD_a$ and $p-r=-\mathrm i b$, writing $C=C_o+C_i$ gives
\[
 \Pi_{o,+}H\Pi_{i,-}=\frac{(p+\mathrm i C_o)(r-\mathrm i C_i)}{D_a}\Pi_{o,+}E\Pi_{i,-}
 =K\frac{C-b}{C+b}\Pi_{o,+}E\Pi_{i,-}.
\]
Here $C_j/(wP_j)=1+O(\delta)$, so $|C+b|\gtrsim |w|(1+P_o+P_i)$.
The projected $Q$ is holomorphic there. Commuting the projectors with $\mathsf M_j$ and undoing the basis change gives
\[
 V=hW T_o^{-1}\Pi_{o,+}(Q-\dot T T_i^{-1})\Pi_{i,-}T_i,\qquad
 \DD_2^{+-}=\bar\partial V+V\DD_i-\DD_oV .
\]
Exchange $(a,m)$ with $(b,n)$ and reverse $K$ for the other line.

\topic{Integration by parts}
Between $U_o(z,w)$ and $U_i(w,z)$ the insertion becomes
$U_o\DD_2^{+-}U_i=\bar\partial_w(U_oVU_i)$.
Integrate against $-\chi(w)/(w-z)^2$. Where $\chi$ varies, the exponential rate is uniformly below $3\pi$.
At fixed transfer, energy and gaps, $\mathcal F_o^{-1}V\mathcal F_i=O(R^{s-2})$ for
$R=|w|\to\infty$, with $s=2,1$ for $J,T$. For stress, scaling the rows of $T_j$ by
$R^{-1},R$ bounds the basis and its inverse. The projectors and $\dot T$ are $O(R)$, while $h=O(R^{-4})$.
The first insertion falls as $R^{-s}$ in this frame. Subtracting its value at $w$ for $|z-w|<R/2$
and bounding both radial tails gives a convolution of order $(1+\log R)R^{-s}$.
The outer circle thus contributes $O((1+\log R)/R)$.
At coincidence $\bar\partial_w\operatorname{FP}(w-z)^{-2}=-\pi\partial_w\delta^{(2)}(w-z)$
yields $\partial_w(\chi U_oVU_i)|_{w=z}$. Since $U_j(z,z)=1$, at most one regular diagonal of type at most $\pi$
remains. The primitive has type at most $\pi$ and $\eta_A,\eta_B=O(\delta)$ at the first site,
giving $2\pi+O(\delta)$ in total. Frequency reversal and conjugation cover $\Im\xi<0$.

\topic{Uniformity}
The terminal factors combine to $1-(z-w)P_t\cot(\xi\alpha_t)E$ since $E^2=0$.
The only possible pole in $|\Re\xi|<2$ is at zero. Rescaling the density coordinate by $\xi$
in both inverse and marked equations pairs this pole with the explicit $\xi$ in the input column,
giving the density variation of Sec.~\ref{sec:match}. At small $\alpha_t$ factor
$\xi P_t\cot(\xi\alpha_t)=(P_t/\alpha_t)[\xi\alpha_t\cot(\xi\alpha_t)]$.
The bracket and its angular derivatives grow polynomially on closed substrips.
At $\Theta_t=0$ use $\sin(\xi\Theta_t)/\Theta_t=\xi\int_0^1\cos(s\xi\Theta_t)\,ds$.

Apply the finite parts of Sec.~\ref{sec:det} to complete phase products.
Keep the circular exclusions, invert large radii and retain each radial vertex integral.
Real analytic resolution of the algebraic radicals, foci, coincidence distances, $P_j=0$ and cutoff and gap ratios
gives finitely many charts with monomial factors times smooth units. Bounded ratios have nonnegative powers.
Use reciprocal coordinates for large arctangent arguments and local angle branches from the sine and cosine.
With Mellin variables $\mathbf p$ for cutoffs and mass ratios, each integral has form
$\int_{[0,1]^d}F(s,\mathbf p,\xi)\prod_j s_j^{a_j+(B\mathbf p)_j-1}\,d^ds$.
The exponents are independent of $\xi$. Taylor subtraction yields denominators $a_j+(B\mathbf p)_j+n$
with integer $n\ge0$. Ordered constant terms involve finitely many derivatives and integrable remainders.
Differentiation preserves the total phase up to polynomial factors in $\xi$, including on boundary faces.
Thus holomorphy and the uniform gap persist. Signed sums precede mass limits, so divergent powers
cancel by continuation from real coupling.

On $|\Re\xi|\le1$ we obtain $|h(x)|\le C(1+|\xi|)^p e^{(3\pi-\epsilon_0)|\Im x|}$ for some $\epsilon_0>0$.
Equation~\lettereq{particular}{10} of the Letter has type at most $2\pi$.
Both reflections of $g=h-R$ extend across overlapping strips by the identity theorem.
Combining Eq.~\lettereq{reflection}{9} of the Letter with parity gives period two, so one strip suffices. Absorbing the polynomial into a smaller gap gives
$|g(x)|\le C'e^{(3\pi-\epsilon)|\Im x|}$ globally. Shifting the period integral of
$g(x)e^{\mathrm i n\pi x}$ up by $\mathrm i Y$ bounds it by $2C'e^{-[(n-3)\pi+\epsilon]Y}$ for $n\ge3$.
Thus $g=a_0+a_1 c_x+a_2\cos(2\pi x)$, with
\[
 a_1=\tfrac12[g(0)-g(1)],\qquad a_2=-\frac{g''(0)}{4\pi^2}-\frac{a_1}{4},\qquad
 a_0=g(0)-a_1-a_2 .
\]

\section{Weak- and strong-coupling limits and the two-point match}\label{sec:match}
\subsection{Inputs for the three harmonics}\label{sec:table-inputs}
The weak- and strong-coupling limits and the coefficient $b^\pm_{\mathcal O}=[x^2]h^\pm_{\mathcal O}$ determine Table~\ref{tab:reconstruction}. We set $|Q|=1$ and use the projections of Sec.~\ref{sec:harmonic}.

\begin{table}[!htb]
\centering
\caption{Inputs for $g=h-R$ at fixed coupling for critical scalars ($+$) and regular fermions ($-$).}
\label{tab:reconstruction}
\vspace{4pt}
\setlength{\tabcolsep}{12pt}
\renewcommand{\arraystretch}{1.45}
\begin{tabular}{@{}cccc@{}}
\toprule
$(\mathcal O,\pm)$ & $g_{\mathcal O}^{\pm}(0)$ & $(g_{\mathcal O}^{\pm})''(0)$ & $g_{\mathcal O}^{\pm}(1)$ \\
\midrule
$(J,+)$ & $-\frac{64}{9\pi^2}$ & $\frac{32}{3}-\frac{3\pi^2}{4}$ & $\frac12$ \\
$(T,+)$ & $-\frac{40}{9\pi^2}$ & $\frac{284}{45}-\frac{\pi^2}{4}$ & $\frac12$ \\
$(J,-)$ & $0$ & $\frac{32}{9}-\frac{3\pi^2}{4}$ & $\frac12-\frac{64}{9\pi^2}$ \\
$(T,-)$ & $0$ & $\frac{28}{15}-\frac{\pi^2}{4}$ & $\frac12-\frac{40}{9\pi^2}$ \\
\bottomrule
\end{tabular}
\end{table}

\topic{Weak- and strong-coupling limits}
Equation~\eqref{eq:log} starts at $x^2$, so $h^-(0)=0$ and only the critical density determinant contributes to $h^+(0)$~\cite{petkou,diab}. At $\lambda=1$ the residual stress connection vanishes as $1-\lambda$. In each diagonal sector of the triangular current inverse, separated insertions give at least two poles, all on one side of the contour. The mixed insertion gives
\[
 \int_0^\infty\frac{4r^2-1}{(1+4r^2)^2}\,dr=\left[-\frac{r}{1+4r^2}\right]_0^\infty=0 .
\]
Thus $h^+(1)=0$.

For $\xi=1-u\to0$ the terminal factor in Sec.~\ref{sec:growth} has residue $-P_t E/\alpha_t$. For the massless current this is $-E/[4\pi K_0(P_t)]$, with $K_0(P)=1/(8P)$. For stress the massive bubble $\alpha_t/(4\pi P_t)$ gives the density moment
\[
 \mathcal I_t=\int\frac{d^2z}{\pi}\,\frac{\Sigma}{2AB(\Sigma^2+t^2)}=\frac{\alpha_t}{2P_t}.
\]
The condition $1+i\mathcal I_t X=0$ fixes $X=i/\mathcal I_t$. Rescaling the density row leaves $-\Tr(\mathcal I^{-1}\delta\mathcal I)/2$, whose variation reproduces the critical scalar response independently of the moment normalization. The fixed-coupling conversions $-uK_T$ for $J$ and $-K_T$ for $T$ give $h^-(1)=1+h^+(0)$ and leave $b^-$ unchanged since $K_T(1)=-1$ and $K_T(u)=O(u^3)$.

\topic{Two gauge exchanges}
For $K=x\mathcal K_0+O(x^2)$, $[x^2]W_A=\Tr\mathcal K_0^2/4$ involves free loops. For the scalar current, charge conjugation eliminates the two triangles on opposite loops. Combining the same-loop terms by transversality and folding the radius at one gives, with $a=\sqrt{1+s^2}$,
\[
 b^+_{J,A}=1-\frac12\int_0^1(s+s^{-2})
 \left[\frac{(2+s^2)(1+2s^2)\operatorname{arsinh}s}{s^2a}-\frac2s-\frac{11s}{3}\right]ds
 =\frac{41}{18}-\frac{\pi^2}{8}.
\]
The critical subtraction uses $\int_0^\infty(12r^2+1)\,dr/(4r^2+1)^2=\pi/2$. With a common lower cutoff, integrating the coefficient of $\operatorname{arsinh}s$ gives
\[
 3a+\frac{2a^3}{3}-\frac{3a}{s}-\frac{2a^3}{3s^3}+2\log\!\left(\frac{s}{1+a}\right)+2\operatorname{arsinh}s .
\]
Integration by parts then gives $-23/9$ from the algebraic terms and $\pi^2/4$ from the logarithms.

For fermions, regulate each exchange by $(\mu_{\rm reg}^2/l^2)^\delta$. With $q^2=1$, $E=(p-k)^2$ and $\nu=1/2+2\delta$, canceling matter denominators leaves $1+5E/2+E^2$ over $E^\nu$ times the four propagators. Analytic continuation of the master integral~\cite{kotikov} gives
\[
 \int\frac{d^3p\,d^3k}{(2\pi)^6p^2(p+q)^2 k^2(k+q)^2 E^v}
 =\frac{J(2v-1)+J(-2v)}{8\pi^2},\qquad
 J(m)=\int_0^1\frac{s^m\operatorname{arsinh}s}{\sqrt{1+s^2}}\,ds .
\]
At $v=\nu,\nu-1,\nu-2$ the values in units of $(4\pi)^{-3}$ are $\pi^3$, $2\pi/\delta$, and $-4\pi/(3\delta)-4\pi/3$ up to $O(\delta)$. Including the factor $\pi^2/2$ and the bubbles gives the rung $I$, self-energy $R$ and current coefficient
\[
 I=-\frac1{384\delta}-\frac{37}{384}+\frac{\pi^2}{128},\qquad
 R=\frac1{768\delta}+\frac{19}{2304},\qquad
 b_J^-=-16(2R+I)=\frac{23}{18}-\frac{\pi^2}{8}.
\]

For stress, the same-loop terms including both metric contacts give $-1/(5\delta)-\pi^2/8$ plus $7/9$ for scalars or $8/45$ for fermions. On opposite loops, integrating over $|l|-|l+q|\in[-1,1]$ at fixed $v=|l|+|l+q|$ gives in both theories
\[
 b_{T,\rm opp}=\int_1^\infty 16^\delta v^{-4\delta}
 \left[\frac{v^2-4}{5}+\frac4{5(v+1)}+\frac4{5(v+1)^2}-\frac4{15(v+1)^4}\right]dv
 =\frac1{5\delta}+\frac{101}{90}+O(\delta).
\]
The logarithms cancel since $\log(16)/4=\log2$. A uniform shear of the analytic regulator gives the translation Ward correction $\mp2/15$, already included in the signed prescription. Counting it once gives $(b^+_{T,A},b^-_T)=(53/30,43/30)-(\pi^2/8)(1,1)$.

\topic{Density fluctuations}
For $K_\sigma=K_0+xK_1+x^2K_2+\cdots$, differentiate $[x^2]W_\sigma=\tfrac14\Tr[(K_0^{-1}K_1)^2-2K_0^{-1}K_2]$. For the current set $P^2=2K^2+t^2$ and $U_\sigma^2=1+P^2+2\sigma t$ with $\sigma=\pm1$. After removing the vacuum rotations the $\bar\partial$ integral localizes at the focus and at $a=(P^2+\sigma t-PU_\sigma)/(4K)$, where $2Ka(a-K)-a(\sigma t)(\sigma t+1)-K/4$ has derivative $-PU_\sigma$. The residues for each orientation, divided by $2\pi^3$, sum to
\[
 \frac1{4P^2}+\frac1{4\sigma t}-\frac{F_\sigma}{24P},\qquad
 F_\sigma=\frac1{U_\sigma}\left(4+\frac{1+2P^2+t^2/P^2}{\sigma t}\right).
\]
Write $\mathcal H=\sum_\sigma F_\sigma-4/P$ for the subtracted kernel. The free mixed term carries $\cos(\pi x)$ and adds $-\pi^3\sum_\sigma F_\sigma/(4P)$ at order $x^2$. The smooth integral through this order is $\pi[4S_x/P+S_{2x}\mathcal H]/(2P)$. Multiplication by $2P/(\pi S_x)$ and subtraction of $4/P$ leave $\cos(\pi x)\mathcal H$, giving $b^+_{J,\sigma}=-\pi^2h_J^+(0)/2=32/9$.

For stress, combine the box and the product of triangles before the angular integral. Substituting $v=\sqrt{1+P^2\pm2t}$ and setting $s=\min(P,1/P)$ gives $b^+_{T,\sigma}=16\int_0^\infty\Phi(P)\,dP$ with
\begin{align*}
 \Phi(P)&=D_{\lessgtr}(P)+\frac{P(8P^4+8P^2+1)}{2\sqrt{1+P^2}}\operatorname{arsinh}s
 -4P(P+1)(P^2-P-1)\log(1+s),\\
 D_<(P)&=-2P^4-2P^3-\frac{47}{6}P^2+P\qquad(P<1),\\
 D_>(P)&=-2P^2-8P-1+\frac{1}{6P}\qquad(P>1).
\end{align*}
Integration by parts below and above unity gives $L-172/45$ and $349/90-L$, respectively, with
\[
 L=\frac{31\sqrt2\operatorname{arsinh}1+112\log2}{30}.
\]
Hence $b^+_{T,\sigma}=8/9$ and $(b^+_J,b^+_T)=(35/6,239/90)-(\pi^2/8)(1,1)$.

\topic{Reconstruction}
The particular solutions satisfy $R^\pm(0)=0$, $R^\pm(1)=\mp1/2$, $(R_J^\pm)''(0)=\pm1+\pi^2/2$ and $(R_T^\pm)''(0)=\mp1$. Using $g''(0)=2b-R''(0)$ gives Table~\ref{tab:reconstruction}. Substitution in the three harmonics of Sec.~\ref{sec:growth} gives Eq.~\lettereq{closed}{13} of the Letter.

\subsection{Matching at fixed ranks}
\topic{From regulated traces to fixed coupling}
The conversion $F_0=j-uK_T$ of the massless current trace $j$ is checked through $u^6$. Beyond this order we assume that hard subgraphs in closed traces factor through the same Ward-normalized insertions as for an open probe, even in overlapping regions. We assume ordered heavy-field decoupling, no further continuous level shift and an uncondensed branch.

\topic{From fixed coupling to fixed ranks}
Since $\lambda_f=k/(-H+\nf/2)=-u-\nf u^2/(2k)+O(k^{-2})$, expanding $2\nf k S_{\lambda_f}$ adds $\nf^2 K_T$ to the disk. The signed stress trace already gives $F_T+K_T$. Substituting $c_{1-u}=-c_u$ and $s_{1-u}=s_u$ into Eq.~\lettereq{closed}{13} of the Letter gives
\begin{equation}
 \begin{aligned}
 c_T(1-u)&=F_T(u)+K_T(u),\\
 F_0(u)+K_T(u)-B(1-u)&=\frac{s_\lambda(c_\lambda-1+2\lambda^2)}{2\pi\lambda u}=D .
 \end{aligned}
 \label{eq:two}
\end{equation}

\topic{From matter charge to flux}
With parity-symmetric subtraction the contacts per flavor are~\cite{ghm}
\[
 X=\frac{H}{8}(c_\lambda-1+2\lambda^2),\qquad
 X_f=\frac{H}{8}(1-c_u+2u^2)=X+\frac{k}{2}.
\]
For scalars $\Re(\Lambda+\zeta)=-N L_a+\nf X+O(1)$. For fermions the contact $\nf k/2$ cancels the midpoint shift in $\Lambda$, leaving $k Q_f+\nf X+O(1)$ with $Q_f=N,H,N-k$ for pairs $1,3+,3-$. Since $2PX/(Nk)=D$, expanding Eq.~\eqref{eq:mag} adds $b_aD$ for scalars or $-f_aD$ for fermions. In pair 1 a shift $\delta_1$ of the exchange level changes both rescaled fermion responses by $2\nf K_T\delta_1$. A shift $\delta_2$ of the second level changes only the current, by $2\nf P\delta_2/N$.

\topic{Direct integration for pair 1}
Independent quadratures agree within the variation from the integration grid and tail fits.
\begin{center}
\vspace{2pt}
\setlength{\tabcolsep}{10pt}
\renewcommand{\arraystretch}{1.28}
\begin{tabular}{@{}lrrr@{}}
\toprule
$\lambda$ & $1/4$ & $1/2$ & $3/4$\\
\midrule
$B$ & $-0.4576904$ & $0.0683155$ & $0.3086694$\\
$j+(1-u)K_T-D$ & $-0.4576729$ & $0.0683146$ & $0.3086688$\\
\bottomrule
\end{tabular}
\vspace{2pt}
\end{center}
\section{Projecting the correlators and reducing the kernel}\label{sec:cubic}
For $i=J,T$ the Ward identity fixes the sum of the two parity-even weights~\cite{op,eo,gpy}. We use $Z_i=E_i+\mathrm i\alpha_i/n_i$, $E_J=-12\gamma$ and $E_T=t_4/4$~\cite{collider,hofman,myers}. For a detector along $x$ the polarizations are $(J_x,J_y)$ and $(T_{xx}-T_{yy},2T_{xy})$. The odd structure has unit off-diagonal flux with the sign fixed by $Z_0$.

\topic{Separating the two parities}
The derivatives $W_{2i},W_{3i}$ of $\log Z$ omit momentum delta functions. Contract $J$ with $v=(1,\mathrm i,0)/\sqrt2$ and $T$ with $vv$. Use $\pm(1,0,0)$ for $W_{2i}$. For $W_{3i}$ put $T$ at $q_1$ and tilt an equilateral triangle by $\beta$,
\[
 q_j=(\cos\phi_j,\;\cos\beta\sin\phi_j,\;\sin\beta\sin\phi_j),\qquad \phi_j=\frac{2\pi(j-1)}{3}.
\]
Time reflection reverses $\beta$ and preserves $v$. Thus $W_{3i}(0)$ selects even parity and $W_{3i}^o=[W_{3i}(\pi/4)-W_{3i}(-\pi/4)]/2$ selects odd parity. Local terms have insufficient transverse spin:
\begin{equation}
 \begin{aligned}
 E_i &= a_i\frac{W_{3i}(0)}{W_{2i}}-b_i,\\
 \alpha_i &= p_i\frac{W_{3i}^o}{W_{2i}},
 \end{aligned}
 \qquad\qquad
 \renewcommand{\arraystretch}{1.32}
 \setlength{\arraycolsep}{7pt}
 \begin{array}{c|rrrrr}
 i & w_i & a_i & b_i & n_i & p_i\\
 \hline
 J & 1/32 & 36 & 21 & 2 & -192\\
 T & 1/1024 & -108 & 189 & 4 & -27648/7
 \end{array}
 \label{eq:projects}
\end{equation}
Here $W_{2i}^{(0)}=\nf kS_u w_i$ for matter currents. The odd $\langle TTT\rangle$ term starts at order $\beta^3$.

\topic{From six components to two}
Factoring the scalar inverse propagator into first-order time operators gives $\partial_3+Q$ with $\Pi=[(\partial_3+Q)^{-1}]_{0^+}$. For sources $B_i=A v_i$ and $g^{ij}=\delta^{ij}-2s v^iv^j$, the subtracted fermion saddle gives, with $z=v\cdot p$, gap $h$ and $E=e_{21}$,
\[
 Q=\begin{pmatrix}-\lambda h&z\\2\bar z-2A-\{z,s\}&\lambda h\end{pmatrix}
 +2u\CC[E,\Pi].
\]
Both theories give the same equation for $Q$ and pair response $\YY$ at energy $t$,
\begin{equation}
 \bar\partial Q=2E+2u[E,\Pi],\qquad
 \YY(X)=-\int\frac{d\nu}{2\pi}
 (\widehat Q_a+i\nu+it/2)^{-1}X(\widehat Q_b+i\nu-it/2)^{-1}.
 \label{eq:projector}
\end{equation}
Each $-q_j$ shifts momenta to its left. Hats add $\mathrm i\Omega\,\mathbf1_2$ for the net frequency shift $\Omega$. With equal velocities and no homogeneous term, large-momentum data agree through one time derivative.

In the basis of pole and vertex variations $\xi=(d,j,e,r,s',y)^t$, the scalar kernel becomes
\[
 L^{-1}\DD_6 L-L^{-1}\bar\partial L=u\mathcal R\YY\mathcal V,
\]
where $L$ is the change of basis and
\[
 \mathcal V\xi=\begin{pmatrix}-d-r&0\\2y&d+s'\end{pmatrix},\qquad
 \mathcal R X=(2X_{12},-X_{11},-X_{22},0,0,X_{11}-X_{22})^t .
\]
Cyclicity brings $\mathcal V$ and $\mathcal R$ together. Since $\mathcal V\mathcal R X=2[E,X]$, the trace reduces to the fermion kernel $\DD X=2u[E,\YY(X)]$ on the span of $\mathrm{diag}(1,-1)$ and $E$.

\topic{Exchanges between insertions}
Write $\kappa=v\cdot K_\perp$, $a=z+\kappa/2$ and $b=z-\kappa/2$. At zero sources
\[
 x_z^2=2|z|^2+h^2,\qquad T_z=u x_z+\lambda h,\qquad
 Q_0(z;h)=\begin{pmatrix}-T_z&z\\(x_z^2-T_z^2)/z&T_z\end{pmatrix}.
\]
For $Q_a=Q_0(a;h_\ell)$ and $Q_b=Q_0(b;h_r)$ the $\nu$ integral gives $\YY_0$ and the exchange sum gives $G_0$,
\begin{equation}
 \YY_0(X)=\sum_{\eta=\pm1}\frac{(1+\eta Q_a/x_a)X(1-\eta Q_b/x_b)}
 {4(x_a+x_b+\mathrm i\eta t)},\qquad
 G_0(z,w)=\frac{\mathcal F_t(z)\mathcal F_t(w)^{-1}}{z-w}.
 \label{eq:vacuum}
\end{equation}
Here $G_0=(\bar\partial-\DD_0)^{-1}$ and $\bar\partial\mathcal F_t=\DD_0\mathcal F_t$ with $\mathcal F_t$ and its inverse bounded. A constant right factor in $\mathcal F_t$ cancels from $G_0$.

\section{Common three-point integrals at arbitrary coupling}\label{sec:integrals}
The two channels differ only in the sources. At momenta $-q_j(\beta)$ from Sec.~\ref{sec:cubic} use $(s_1,A_2,A_3)$ for $\langle TJJ\rangle$ and $(s_1,s_2,s_3)$ for $\langle TTT\rangle$. Their two-point normalizations use $(A_1,A_2)$ or $(s_1,s_2)$ at opposite unit momenta.

\topic{Insertions on a pair of lines}
Let $R_a$ and $R_b$ be the resolvents in Eq.~\eqref{eq:projector}. A subscript $I$ denotes total differentiation at zero sources, including the variation of $\Pi$ in $Q$. The product rule distributes the labels $I$ between the two lines,
\[
 \DD_I X=-2u\left[E,\int\frac{d\nu}{2\pi}
 \sum_{L\sqcup R=I}(R_a)_L\,X\,(R_b)_R\right].
\]
Either subset may be empty. Using $\delta R_a=-R_a\,\delta\widehat Q_a\,R_a$ and likewise for $R_b$ counts each placement once. The combination $Y_I=G_0\DD_I$ attaches all intervening exchanges to the marked pair.

\topic{Integration over the two loops}
The regulated trace per flavor pair is
\begin{equation}
 \II[\mathcal A]=\frac12\operatorname{FP}_{M\to\infty}\operatorname{FP}_{\mu\to0^+}
 \sum_{\ell,r=0}^3\omega_\ell\omega_r
 \int_{\mathbb C}\frac{d^2\kappa}{2\pi^2}
 \int_{\mathbb R}\frac{dt}{2\pi}\,
 \Tr_{\perp,2}\mathcal A(h_\ell,h_r;\kappa,t).
 \label{eq:measure}
\end{equation}
Here $h_\ell=\mu+\ell M$, $\omega=(1,-3,3,-1)$ and $\operatorname{FP}$ denotes the finite part in Sec.~\ref{sec:det}. For $m$ marked pairs the remaining trace sums the two components of $X$ and integrates one transverse momentum per pair,
\begin{equation}
 \Tr_{\perp,2}[\mathcal A_1\cdots\mathcal A_m]
 =\int\prod_{j=1}^{m}\frac{d^2z_j}{\pi}\,
 \tr_2\!\left[\mathcal A_1(z_1,z_2)\cdots \mathcal A_m(z_m,z_1)\right].
 \label{eq:sites}
\end{equation}
Each wave shifts $(a,b)$ by $(\Delta,0)$ or $(0,-\Delta)$, where $\Delta=-v\cdot q_j$. The order reverses on the second line. Include the frequency shift $-q_{j,3}$ along each path and strip the overall delta function once. The order of limits is fixed in Sec.~\ref{sec:det}.

\topic{One, two or three marked pairs}
A third derivative of Eq.~\eqref{eq:log} either acts on a marked pair or marks a new one via $\delta G=G\,\delta\DD\,G$. The two- and three-point responses are
\begin{align}
 P_{2i}&=\II\big[(G_0-\CC)\DD_{12}+Y_1Y_2\big],\label{eq:twointegral}\\
 P_{3i}(\beta)&=\II\big[(G_0-\CC)\DD_{123}
 +Y_1Y_{23}+Y_2Y_{13}+Y_3Y_{12}
 +Y_1Y_2Y_3+Y_1Y_3Y_2\big].
 \label{eq:integrals}
\end{align}
Only the first term in each line requires the single-exchange subtraction. In Eq.~\eqref{eq:integrals} the next three terms place two sources on one pair and the remaining source on another. The last two give distinct cyclic orders on three pairs. Four projections remain unevaluated at generic $u$,
\begin{equation}
 P^e_{3i}=P_{3i}(0),\qquad
 P^o_{3i}=\frac{P_{3i}(\pi/4)-P_{3i}(-\pi/4)}2,\qquad i=J,T .
 \label{eq:four}
\end{equation}

\topic{Dividing by the two-point response}
At fixed ranks Sec.~\ref{sec:match} gives $P_{2J}=(F_0+K_T)/64$ and $P_{2T}=(F_T+K_T)/2048$. They enter through the denominators in Eq.~\eqref{eq:projects}. Before converting the matter current to magnetic flux, the coefficients of $\nf/k$ are
\begin{align}
 \BB_J^f&=\frac{32}{S_u}\left[36P^e_{3J}-96\mathrm i P^o_{3J}-(21+Z_0)P_{2J}\right],
 \label{eq:normalizedJ}\\
 \BB_T^f&=\frac{1024}{S_u}\left[-108P^e_{3T}-\frac{6912\mathrm i}{7}P^o_{3T}-(189+Z_0)P_{2T}\right].
 \label{eq:normalizedT}
\end{align}
The negative-mass regulators have total weight $-1$ and shift the level by $+1/2$ per flavor. Both coefficients already include $-\mathrm i Z_0\pi u^2/2$.

\section{The current rotation and the minimum energy flux}\label{sec:flux}
The common kernel fixes the repeated exchanges. The only possible mismatch when closing the trace comes from the single exchange subtracted in Eq.~\eqref{eq:log}. For sources on one boundary, angular averaging and the signed mass moments cancel local terms. For net displacement $(r,r)$ with $r\ne0$, the closing Cauchy kernel is $1/(-r)$.

\topic{Assumption on surface terms}
We assume that commutators of the basis change with the cutoff vanish in the ordered limit of Sec.~\ref{sec:det}, including overlapping large-momentum regions, frequency translations and the critical density moment. Only the displaced subtractions can then differ.

\topic{Why only the current rotates}
Passing from pair and relative energies to individual line energies has unit Jacobian. The displaced term factorizes into planar responses at auxiliary levels $NH$ and $-kH$. In $\langle TTT\rangle$ one factor vanishes by charge conjugation since it contains a single current. In $\langle TJJ\rangle$ both current legs and the state normalization enter as in Eq.~\eqref{eq:mag}. With $y=\pi\nf P/16=\nf Hs_u/8$,
\begin{equation}
 \begin{aligned}
 \BB_T^b-\BB_T^f &= 0,\\
 \frac{\nf}{k}(\BB_J^b-\BB_J^f)
 &= -2iyZ_0\left(\frac1{kH}+\frac1{NH}\right)
 =-\frac{2iyZ_0}{Nk}=\frac{\nf}{k}U.
 \end{aligned}
 \label{eq:shift}
\end{equation}
This is precisely the rotation of $Z_J$ from the Abelian gauge field in pair 1.

\topic{The radial projection}
The smaller eigenvalue of the normalized energy matrix gives
\begin{equation}
 d_i=1-|Z_i|=-\frac{\nf}{k}\Re(\bar Z_0\BB_i^f)+O(k^{-2}).
 \label{eq:radial}
\end{equation}
For changes $\delta$ from planar values, $d_i=c_u\delta E_i-s_u\delta\alpha_i/n_i+O(k^{-2})$. The current rotation contributes $(\delta E_J,\delta\alpha_J/2)=(\nf/k)\chi(s_u,c_u)$, which cancels in $d_J$. The level shift is also tangential. Positivity of $1-E_i^2-(\alpha_i/n_i)^2=2d_i+O(k^{-2})$ requires $\Re(\bar Z_0\BB_i^f)\leq0$.

\topic{Weak fermionic coupling}
For the polarization of zero planar flux the two-particle amplitude vanishes in the detector direction, eliminating interference with virtual corrections. Four-particle states contribute first~\cite{guoli,glr}. Exchanging particles within a pair cancels interference between current attachments. For stress all amplitudes, including the gauge vertex of $T$, must be summed before squaring. This gives Eq.~\lettereq{rates}{36} of the Letter, with $d_T>d_J>0$. The scalar comparison assumes no additional detector term upon continuation to the four-particle cut. Critical scalar fluctuations reverse the ordering as $\lambda\to0$~\cite{guoli}.

\topic{An Abelian check}
For $U(1)$ with Dirac fermions at large level $\ell=k_\psi$, Eqs.~(F.27), (F.28) and (F.36) of Ref.~\cite{ump} give $(-1+S/W,D/W)$ for the proper current in their notation. The photon factors rotate the external legs, so $d_J=S/W-(D/W)^2/2+O(\ell^{-4})$. At coupling $2\pi/\ell$ this gives
\[
 d_J^{U(1)}=\ell^{-2}\left[\frac{44}{9}-\frac{\pi^2}{2}
 +\nf\left(\frac{14}{9}-\frac{\pi^2}{8}\right)\right]+O(\ell^{-4}).
\]
The term linear in $\nf$ matches Eq.~\lettereq{rates}{36} of the Letter, while a flavor-independent term survives at rank one. In Eqs.~(F.35) and (F.69) the coefficients of $\nf^2/\ell^2$ in the irreducible $C_m$ and $2C_T/3$ are $23/18-\pi^2/8$ and $43/30-\pi^2/8$, reproducing the two-exchange curvatures in Sec.~\ref{sec:match}.
\endgroup
\ifdefined\letterversion
  \expandafter 
\fi
\small
\phantomsection\addcontentsline{toc}{section}{References}
\setlength{\bibsep}{3pt plus 1pt}
\bibliographystyle{apsrev4-2}
\bibliography{references}

\fi
\end{document}